\documentclass[10pt,journal]{IEEEtran}
\usepackage[letterpaper,left=1in,right=1in,top=1in,bottom=1in]{geometry}
\usepackage{amsmath,amssymb,amsthm,bm,graphicx,booktabs,array,cite,url}
\usepackage{algorithm,algpseudocode}
\usepackage{tikz}
\usetikzlibrary{arrows.meta,positioning,shapes.geometric,calc,decorations.pathmorphing,decorations.pathreplacing}
\usepackage{longtable,float}
\usepackage[caption=false,font=footnotesize]{subfig}
\usepackage[hidelinks,hypertexnames=false]{hyperref}
\newtheorem{theorem}{Theorem}
\newtheorem{proposition}{Proposition}
\newtheorem{lemma}{Lemma}
\newtheorem{corollary}{Corollary}
\newcommand{\E}{\mathbb E}
\newcommand{\Prb}{\mathbb P}
\newcommand{\J}{\mathcal J}
\newcommand{\pos}[1]{\left[#1\right]^+}
\newcommand{\ind}{\mathbf 1}
\newcommand{\HH}{\mathsf H}
\newcommand{\cP}{C_{\mathrm P}}
\newcommand{\cV}{C_{\mathrm V}}
\newcommand{\Pcal}{\mathcal P}
\newcommand{\Acal}{\mathcal A}

\newcommand{\Out}{\mathcal O}
\newcommand{\Rstar}{R^\star}
\newcommand{\rP}{{\mathrm P}}
\newcommand{\rV}{{\mathrm V}}
\newcommand{\Fl}{\underline F}
\newcommand{\Rb}{\bar R}
\newcommand{\Chat}{\widehat C}
\newcommand{\NFrames}{20\,000}
\newcommand{\EtaP}{0.0068}
\newcommand{\EtaV}{0.0118}
\newcommand{\AlphaP}{0.0018}
\newcommand{\AlphaV}{0.0068}
\newcommand{\Floor}{0.0186}
\newcommand{\RFRR}{0.04999}

\newcommand{\RFRTq}{0.04297}
\newcommand{\RFRCond}{0.119}
\newcommand{\RFRGuar}{0.03999}
\newcommand{\RFRAdm}{42.1}
\newcommand{\RFRPq}{13.9}
\newcommand{\GainFixed}{142}
\newcommand{\GainEq}{270}
\newcommand{\GainHalf}{27}
\newcommand{\GainBob}{3.2}

\newcommand{\DiffBobLo}{11.7}
\newcommand{\DiffBobHi}{14.8}

\newcommand{\CdiRatio}{2.3}
\newcommand{\CdiPq}{25.1}
\newcommand{\CdiShiftPq}{27.5}

\newcommand{\GenieRatio}{4.6}

\newcommand{\LocalMaxPq}{15.4}
\newcommand{\NomPq}{23.9}

\newcommand{\MirPq}{39.5}
\newcommand{\UniPq}{27.9}

\newcommand{\WideCost}{71}
\newcommand{\ReflPq}{16.4}
\newcommand{\NearPq}{97.2}
\newcommand{\NearWidePq}{96.5}
\newcommand{\StalePq}{18.9}
\newcommand{\CurPq}{14.1}
\newcommand{\StaleUnrel}{8.4}

\newcommand{\FixedCode}{(0.1,0.35,0.50,0.35)}
\newcommand{\SwTwenty}{2}
\newcommand{\SwTwentyBase}{1\,553}
\newcommand{\SwThirty}{32}
\newcommand{\SwThirtyBase}{2\,255}
\newcommand{\WRisk}{0.20}
\newcommand{\WLowLED}{1}
\newcommand{\WLowRate}{0.0122}
\newcommand{\WLowU}{0.036}
\newcommand{\WLowSep}{0.0034}
\newcommand{\WHighLED}{3}
\newcommand{\WHighRate}{0.0745}
\newcommand{\WHighU}{0.009}
\newcommand{\WHighSep}{0.0314}

\newcommand{\MainRateFive}{0.0006}

\newcommand{\ACRateFive}{0.179}
\newcommand{\ACRateTwo}{0.121}

\newcommand{\ACBound}{0.08}
\newcommand{\ACRateOne}{0.0697}
\newcommand{\ACAdmOne}{39}
\newcommand{\ACPqOne}{0.38}
\newcommand{\DivQuarter}{0.0285}
\newcommand{\DivOne}{0.0511}
\newcommand{\DivFour}{0.0600}
\newcommand{\MWKone}{0.0314}
\newcommand{\MWKfour}{0.0521}
\newcommand{\MWKfourNorm}{0.0339}

\newcommand{\LatticePts}{202\,603}
\newcommand{\BBEvals}{26}
\newcommand{\ScanFrames}{40}
\newcommand{\Scanms}{679}
\newcommand{\BBms}{5.5}
\newcommand{\EnumCount}{3\,128\,125}
\newcommand{\EnumDirect}{0.07043}
\newcommand{\EnumFrontier}{0.07044}
\newcommand{\MIErr}{$3.88\times10^{-8}$}
\newcommand{\MIPoints}{401}
\newcommand{\NTests}{95}
\newcommand{\MaxGap}{$2.00\times10^{-4}$}

\newcommand{\LossFBLTk}{27}
\newcommand{\LossFBLOk}{69}
\newcommand{\LossFBLGenieOk}{27}

\newcommand{\ThetaGainInf}{2.1}
\newcommand{\ThetaGainTk}{2.5}
\newcommand{\ThetaGainOk}{4.3}
\newcommand{\TauInf}{0.272}
\newcommand{\TauOk}{0.283}

\newcommand{\KappaN}{8.4\times10^{4}}

\newcommand{\FitTau}{-0.002}
\newcommand{\FitTauMax}{0.009}
\newcommand{\CopIndep}{2.2}

\newcommand{\CopNegNine}{0.0}
\newcommand{\CopPosNine}{18.3}
\newcommand{\CopPosSix}{10.9}

\newcommand{\CopMax}{24.1}
\newcommand{\CopMaxTen}{35.4}

\newcommand{\PqdWorst}{0.2099}

\newcommand{\ACFblOneTk}{0.062}
\newcommand{\ACFblOneOk}{0.038}

\newcommand{\TunedEpsRfr}{0.275}
\newcommand{\BaseRatio}{1.73}
\newcommand{\TunedRatio}{1.74}
\newcommand{\ScenAdv}{26.2}
\newcommand{\ScenLaw}{21.5}

\newcommand{\NomStateFrac}{37}
\newcommand{\TunedStateFrac}{29}
\newcommand{\NomStateMax}{23.1}
\newcommand{\RfrAdv}{17.9}
\newcommand{\RfrStateWorst}{18.3}
\newcommand{\RfrStateMix}{15.9}
\newcommand{\TunedEpsNom}{0.162}
\newcommand{\LadderKcertBand}{20.2}
\newcommand{\LadderKcert}{0.0018}
\newcommand{\LadderBandDb}{0.33}
\newcommand{\LadderWoneLoss}{79}
\newcommand{\LadderWtwoLoss}{41}
\newcommand{\LadderKLLoss}{40}
\newcommand{\LadderTVLoss}{64}

\newcommand{\LadderBandKs}{0.053}

\newcommand{\LeakFull}{52}
\newcommand{\LeakSmall}{6}
\newcommand{\ShStat}{60}
\newcommand{\ShRob}{42}
\newcommand{\ShLib}{36.8}
\newcommand{\ShRad}{7.1}
\newcommand{\ShDep}{1.5}

\newcommand{\ShRadTen}{19}

\newcommand{\ShLibWide}{80}
\newcommand{\ShLibSeedLo}{36.6}
\newcommand{\ShLibSeedHi}{37.0}

\newcommand{\ZoneRob}{9}
\newcommand{\ZoneRobTwo}{26}
\newcommand{\ZoneRadTwo}{22}
\newcommand{\ZoneFblTk}{14}
\newcommand{\ZoneFblOk}{41}

\newcommand{\CoupGainLo}{0.9}
\newcommand{\CoupGainHi}{1.9}
\newcommand{\CoupThetaOneHi}{2.3}
\newcommand{\CoupOutMax}{13.2}
\newcommand{\CoupTauWeak}{0.09}
\newcommand{\CoupTauStrong}{0.16}
\newcommand{\ValNaQuarter}{0.198}
\newcommand{\ValRigQuarter}{0.042}
\newcommand{\ValNaK}{0.333}
\newcommand{\ValRigK}{0.287}

\graphicspath{{figures/}}
\title{Robust Secrecy Frontiers for Cascaded Multiwire-PLC/Multi-LED VLC Links Under Marginal, Dependence, and Finite-Blocklength Uncertainty}
\author{Mehdi~Korki,~\IEEEmembership{Senior Member,~IEEE,}
Felipe~A.~P.~de~Figueiredo,
Hadi~Zayyani,~\IEEEmembership{Member,~IEEE,}
and~Rausley~A.~A.~de~Souza,~\IEEEmembership{Senior Member,~IEEE}%
\thanks{This work has been submitted to the IEEE for possible publication. Copyright may be transferred without notice, after which this version may no longer be accessible.}%
\thanks{This work has been partially funded by the xGMobile Project XGM-AFCCT-2026-8-27-1 with resources from EMBRAPII/MCTI (Grant 052/2023 PPI IoT/Manufatura 4.0), by CNPq (302085/2025-4, 306199/2025-4), FAPEMIG (APQ-03162-24, APQ-05305-23, PPE-00124-23, RED-00194-23), and by FINEP (n\textsuperscript{o} 1060/2 contract 01.25.0883.00), by RNP, with resources from MCTIC, Grant No.\ 01245.020548/2021-07, under the Brazil 6G project of the Radiocommunication Reference Center of Inatel, Brazil. We also acknowledge the support of ABRINT, MODIRUM/GESPI, NIC.br, Volkswagen Truck \& Bus, and Ericsson Brazil.}%
\thanks{M. Korki is with the School of Engineering, Swinburne University of Technology, Melbourne, Australia (e-mail: mkorki@swin.edu.au).}%
\thanks{F. A. P. de Figueiredo, H. Zayyani, and R. A. A. de Souza are with the National Institute of Telecommunications (Inatel), Santa Rita do Sapuca\'{\i}, Brazil (e-mail: felipe.figueiredo@inatel.br, hadi.zayyan@posdoc.inatel.br, rausley@inatel.br).}}
\begin{document}
\maketitle
\begin{abstract}
Power-line communication (PLC) can backhaul visible-light communication (VLC) access points, but an eavesdropper may tap both media. For a trusted decode-and-forward link with multiwire PLC reception, selectable LEDs, and binary inputs, we design the largest rate whose worst-case secrecy outage stays below $\epsilon$ when Eve's channel laws and their cross-hop dependence are uncertain, and an approximate finite-blocklength counterpart. Specializing improved Fr\'echet bounds, any marginal class enters only through worst-case thresholds and any dependence knowledge through a copula lower bound, so the joint design of rate, randomization, time split, powers, and LED reduces to a scalar split of the outage budget, and the value of dependence knowledge is bounded by a comonotone gain computable from the marginals. Wasserstein-$p$ sets inflate a mean calibration error of $r$\,dB to at least $ru^{-1/p}$\,dB at outage level $u$. In a synthetic indoor scenario with a protected zone at $\epsilon=0.05$, robustness costs $\ZoneRob\%$ of the law-known rate and frames of $10^3$ uses a further $\ZoneFblOk\%$. Without the zone, at $\epsilon=0.2$, a worst-in-library adversary drives the outage to $\RfrAdv\%$, whereas scenario and tuned designs offering $\BaseRatio$ times the rate exceed $\epsilon$ under in-class laws; here library coverage dominates the robustness cost and dependence costs under $2\%$.
\end{abstract}
\begin{IEEEkeywords}
Physical-layer security, power-line communication, visible-light communication, distributionally robust design, finite blocklength.
\end{IEEEkeywords}

\section{Introduction}
\IEEEPARstart{L}{ight-emitting} diode (LED) luminaires are connected to the mains, so power-line communication (PLC) is a natural backhaul for visible-light communication (VLC) access points \cite{komine2003,ma2013,ma2017jocn}. Integrated PLC--VLC links have been characterized by measurement \cite{nlom2018} and analyzed in terms of outage, error probability, and capacity \cite{jani2020,jani2021tbc}, and Silva \emph{et al.} proposed a cascade in which several PLC sites combine multiple wire pairs and the optical hop is served by one of several LEDs \cite{silva2025}. Whether such diversity also supports \emph{confidential} delivery is a different question, because an eavesdropper (Eve) can tap the power line and the optical broadcast at the same time.

What a designer can guarantee is limited by three kinds of uncertainty. Eve's channel laws are threat assumptions, not measurements; the dependence between her two observations is unknown, whereas two-hop secrecy-outage analysis customarily assumes independence; and frames are finite, while secrecy guarantees are usually asymptotic. Meanwhile, the controller has coupled levers (confidential rate, per-hop randomization rates, PLC/VLC time split, both powers and the active LED) and uses finite constellations, for which more power need not increase secrecy \cite{raghava2010,aghdam2019}. This paper asks how much rate each kind of uncertainty costs and which description of it is fit for an outage constraint.

\subsection{Related Work}
Physical-layer security (PLS) has been studied separately in PLC and in VLC. Following the wiretap paradigm \cite{wyner1975,bloch2008}, PLC secrecy has been studied with measured channels \cite{pittolo2014,camponogara2021sj}, correlated log-normal models \cite{salem2017}, impulsive noise \cite{ahiadormey2021}, whose bursty structure can be modeled as block-sparse and mitigated by Bayesian recovery \cite{korki2016tcom,korki2016tsp}, wireless eavesdroppers \cite{camponogara2020sj,camponogara2022}, and copula models of the main/wiretap correlation \cite{mohan2023}; Kong \emph{et al.} designed robust outage-constrained beamforming for hybrid PLC/wireless relaying \cite{kong2025}. VLC secrecy has been studied through amplitude-constrained capacity bounds \cite{wang2018tcom}, discrete inputs \cite{arfaoui2018}, beamforming with uncertain eavesdroppers \cite{mostafa2015,mostafa2016}, stochastic geometry \cite{yin2018,cho2018,cho2018twc,itodo2026}, and orientation-aware access-point selection \cite{abumarshoud2021}; see \cite{arfaoui2020}.

Most studies on hybrid PLC/VLC systems and secure two-hop links rely on known channel statistics. Under this assumption, secrecy-outage expressions were derived for PLC/VLC networks with a protected zone around the relay \cite{zhao2023} and with non-orthogonal multiple access (NOMA) users \cite{zhao2024}. For decode-and-forward (DF) relaying, Zheng \emph{et al.} \cite{zheng2015} and Liu \emph{et al.} \cite{liu2016} jointly optimized code rates and power subject to a secrecy-outage constraint, using known channel-distribution information (CDI) and separate codebooks at the source and relay. Resource allocation with discrete constellations was later studied by Senigagliesi \emph{et al.} \cite{senigagliesi2019}. The underlying conditional secrecy-outage formulation traces back to Zhou \emph{et al.} \cite{zhou2011}.

Robustness, dependence, and finite length have so far been treated separately. Outage-constrained and distributionally robust secure transmission mostly uses norm-, moment-, or Wasserstein-based sets with beamforming variables \cite{ma2014,liu2019,wang2026}; distributionally robust chance constraints over Wasserstein balls reduce to conditional value-at-risk (CVaR) constraints \cite{xie2021,chen2023orl}, and scenario designs replace the set by samples \cite{campi2008}. Dependence has been handled in secrecy analysis by worst- and best-case bounds over all joint laws with given marginals \cite{besser2021tcom,besser2021} and by parametric copulas \cite{ghadi2021,mohan2023}. In risk aggregation, bounds that combine partial dependence information with the marginals are the improved Fr\'echet--Hoeffding bounds \cite{tankov2011,lux2017}, which are known to be loose when that information is weak \cite{embrechts2013} and whose behavior under marginal ambiguity was studied in \cite{bartl2022}. Second-order achievability bounds for wiretap channels \cite{tan2012,yang2019} extend the normal approximation of \cite{polyanskiy2010} to secrecy, soft covering gives nonasymptotic leakage bounds \cite{cuff2013}, and finite-length secrecy over fading channels has been analyzed in \cite{mamaghani2024}. Lower-CDF bands are probability boxes \cite{williamson1990}.

Table~\ref{tab:literature} compares this paper with the closest works; ``uncertain Eve law'' means a set of laws or of channel errors rather than a single known distribution (for \cite{kong2025,wang2026}, an uncertainty model of Eve's channel), and ``unknown dependence'' means that the cross-hop joint law is not fixed.

\begin{table}[t]
\caption{Closest prior work (\checkmark: treated; --: not treated). R: rate/code parameters, T: time split, P: power, A: access point/LED, BF: beamformer}
\label{tab:literature}
\centering\footnotesize\setlength{\tabcolsep}{2.2pt}
\begin{tabular}{@{}lccccccc@{}}\toprule
Work & \rotatebox{90}{PLC--VLC} & \rotatebox{90}{Eve on both hops} & \rotatebox{90}{Finite input} & \rotatebox{90}{Uncertain Eve law} & \rotatebox{90}{Unknown dependence} & \rotatebox{90}{Finite blocklength} & \rotatebox{90}{Designed}\\\midrule
Zhao \emph{et al.} \cite{zhao2023,zhao2024} & \checkmark & \checkmark & -- & -- & -- & -- & --\\
Zheng \emph{et al.} \cite{zheng2015} & -- & \checkmark & -- & -- & -- & -- & R,P\\
Senigagliesi \emph{et al.} \cite{senigagliesi2019} & -- & -- & \checkmark & -- & -- & -- & P\\
Kong \emph{et al.} \cite{kong2025} & -- & \checkmark & -- & \checkmark & -- & -- & BF\\
Wang \emph{et al.} \cite{wang2026} & -- & -- & -- & \checkmark & -- & -- & BF\\
Besser--Jorswieck \cite{besser2021tcom} & -- & -- & -- & -- & \checkmark & -- & R\\
Mamaghani \emph{et al.} \cite{mamaghani2024} & -- & -- & -- & -- & -- & \checkmark & R,P\\
This work & \checkmark & \checkmark & \checkmark & \checkmark & \checkmark & \checkmark & R,T,P,A\\\bottomrule
\end{tabular}
\end{table}

\subsection{Contributions and Their Scope}
We separate specializations of known results from what is new.
\begin{itemize}
\item \emph{Specializations.} Theorem~\ref{thm:frechet} is the bivariate lower-orthant case of the improved Fr\'echet bound with marginal classes, stated because it makes the design agnostic to how the classes are described. Proposition~\ref{prop:w1} specializes the Wasserstein--CVaR equivalence to dB thresholds and makes explicit that a mean calibration error of $r$\,dB costs at least $ru^{-1/p}$\,dB of threshold at outage level $u$.
\item \emph{New: joint frontier and value of dependence.} The joint design collapses to a scalar split of the outage budget for any marginal and dependence class (Theorem~\ref{thm:frontier}), and knowing the dependence can raise the rate by at most a comonotone gain computable from the marginals (Corollary~\ref{cor:dep}).
\item \emph{New: approximate finite-blocklength frontier.} Under per-hop normal approximations and a total-variation composition lemma, the frontier becomes a time-share crossing with second-order loss $(\tau^{3/2}B_\rP+(1-\tau)^{3/2}B_\rV)/\sqrt n$ (Theorem~\ref{thm:fbl}, Corollary~\ref{cor:second}); we check the approximation against a rigorous nonasymptotic bound.
\item \emph{New: certified search.} Eve's conditional PLC law is a scale family (Lemma~\ref{lem:scale}), and only first-hop quantile jumps can be maximizers, which gives a search with a certified gap (Proposition~\ref{prop:lattice}).
\item \emph{Evaluation with tests that can fail.} A worst-in-library adversary, per-state outage, outage-matched data-driven baselines, ambiguity sets calibrated to one declared error, a physically coupled eavesdropper, and a Shapley decomposition of the rate loss.
\end{itemize}
All results are model-conditional and synthetic. The sampling-error control of Section~\ref{sec:search} is a numerical safeguard for laws the designer declares, not a guarantee learned from measurements of a passive Eve.

The rest of the paper is organized as follows. Section~\ref{sec:model} presents the system model and Section~\ref{sec:qualification} presents the coding event and the ambiguity classes. Sections~\ref{sec:frontier}--\ref{sec:search} derive the asymptotic frontier, its finite-length counterpart, and the certified search. Section~\ref{sec:results} presents numerical results and Section~\ref{sec:conclusion} concludes the paper. The main symbols are listed in the supplement. Throughout, $[x]^+=\max\{x,0\}$; logarithms are base two unless written $\ln$; $F^{-1}(q)=\inf\{x:F(x)\ge q\}$; $h\in\{\rP,\rV\}$ indexes hops.

\section{System Model}\label{sec:model}
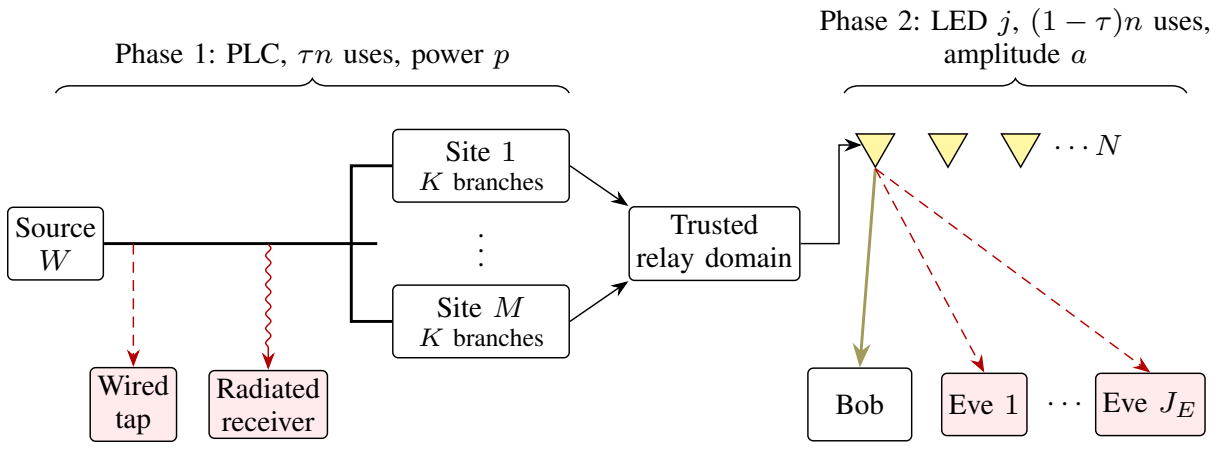
\begin{figure}[t]
\centering
\resizebox{\columnwidth}{!}{%
\begin{tikzpicture}[font=\footnotesize,>=Stealth,
 box/.style={draw,rounded corners=1.5pt,minimum height=7mm,align=center,fill=white,inner sep=2pt},
 eve/.style={draw,fill=red!8,rounded corners=1.5pt,minimum height=6mm,align=center,inner sep=2pt},
 led/.style={draw,isosceles triangle,isosceles triangle apex angle=60,shape border rotate=-90,fill=yellow!45,minimum size=3.2mm,inner sep=0pt}]
\node[box] (src) at (0,0) {Source\\$W$};
\draw[thick] (src.east) -- (3.1,0);
\node[box,minimum width=17mm] (s1) at (4.1,0.75) {Site $1$\\[-1pt]{\scriptsize $K$ branches}};
\node[box,minimum width=17mm] (sM) at (4.1,-0.75) {Site $M$\\[-1pt]{\scriptsize $K$ branches}};
\node at (4.1,0.04) {$\vdots$};
\draw[thick] (2.85,0) -- (2.85,0.75) -- (s1.west); \draw[thick] (2.85,0) -- (2.85,-0.75) -- (sM.west);
\node[box,minimum width=14mm] (relay) at (6.35,0) {Trusted\\relay domain};
\draw[->] (s1.east) -- (relay.north west); \draw[->] (sM.east) -- (relay.south west);
\node[eve] (ept) at (0.75,-1.55) {Wired\\tap};
\node[eve] (epr) at (2.05,-1.55) {Radiated\\receiver};
\draw[densely dashed,->,red!70!black] (0.75,0) -- (ept.north);
\draw[decorate,decoration={snake,amplitude=.7pt,segment length=4pt,post length=1.5mm},->,red!70!black] (2.05,0) -- (epr.north);
\foreach \x/\j in {7.9/1,8.6/2,9.3/3}{\node[led] (L\j) at (\x,0.95) {};}
\node at (9.95,0.95) {$\cdots N$};
\draw[->] (relay.east) -- (7.55,0) |- (L1.west);
\node[box,minimum width=10mm] (bob) at (7.75,-1.55) {Bob};
\node[eve] (ev1) at (8.95,-1.55) {Eve $1$};
\node at (9.75,-1.55) {$\cdots$};
\node[eve] (ev2) at (10.55,-1.55) {Eve $J_E$};
\draw[->,thick,yellow!55!black] (L1.south) -- (bob.north);
\draw[->,densely dashed,red!70!black] (L1.south) -- (ev1.north);
\draw[->,densely dashed,red!70!black] (L1.south) -- (ev2.north);
\draw[decorate,decoration={brace,amplitude=4pt}] (0,1.45) -- (4.95,1.45) node[midway,above=3pt] {Phase 1: PLC, $\tau n$ uses, power $p$};
\draw[decorate,decoration={brace,amplitude=4pt}] (7.6,1.45) -- (10.9,1.45) node[midway,above=3pt,align=center] {Phase 2: LED $j$, $(1-\tau)n$ uses,\\amplitude $a$};
\end{tikzpicture}}
\caption{Cascaded multiwire-PLC/multi-LED VLC link. In phase~1 the source sends a wiretap codeword over PLC to $M$ sites with $K$ branches each; a wired tap and a radiated-emission receiver overhear. In phase~2 the decoded message is re-encoded with fresh randomness and sent from one LED; $J_E$ colluding optical eavesdroppers pool their observations.}
\label{fig:system}
\end{figure}

\subsection{Network, Protocol, and Assumptions}
A source transmits a message $W$ to a trusted relay domain of $M$ PLC receiving sites with $K$ branches each (Fig.~\ref{fig:system}); the decoded message is forwarded to one of $N$ LEDs while the others keep their DC illumination. A frame has $n$ real channel uses, $\tau n$ on PLC and $(1-\tau)n$ on VLC; a rate $R$ means $nR$ confidential bits per frame. Each hop uses a public wiretap code with fresh private randomness of rate $d_h$. The controller knows the legitimate state $S$; its action, including whether the frame is admitted, is public and a function of $S$ only, so it reveals the state but not $W$; Eve is passive, knows the action, the codebooks and its own channels, and is positioned before the action is chosen. Eve's coefficients are constant over a frame.

Section~\ref{sec:results}-G examines four modeling assumptions. (A1) \emph{Trusted relay domain:} Sites and LED drivers act as infrastructure nodes that exchange decoded bits, rather than raw samples, over an interconnect protected by pre-installed keys. Consequently, a single site is selected to serve each frame. This setup is practical when a single operator owns and installs both the luminaires and the PLC modems, and it allows the interconnect to use the same wiring that Eve taps. (A2) \emph{State knowledge:} Channel gains and the frame-constant impulsive-noise state are known before transmission, for instance from a preamble. (A3) \emph{Channels:} We consider flat PLC with real antipodal signaling alongside line-of-sight (LOS) VLC. (A4) \emph{Threat laws:} Eve's optical position law is independent of Bob's position.

\subsection{Signal and Channel Model}
PLC uses equiprobable antipodal symbols $X\in\{\pm1\}$ with normalized power $p\in\Pcal$; the selected LED emits $P_{\rm dc}+aX$ with $a\in\Acal$, $0\le a\le\min\{P_{\rm dc},P_{\rm pk}-P_{\rm dc}\}$; $\Pcal,\Acal$ are finite hardware sets. After normalization, an observation is $\sqrt\gamma X+N$, $N\sim\mathcal N(0,1)$. Its information density $\iota=1-\log_2(1+e^{-2\gamma-2\sqrt\gamma N'})$, $N'\sim\mathcal N(0,1)$, has mean and variance
\begin{equation}
\J(\gamma)=\E[\iota],\qquad V(\gamma)=\mathrm{Var}[\iota],
\label{eq:mi}
\end{equation}
the binary-input mutual information and channel dispersion; $\J$ increases from $0$ to $1$, while $V$ vanishes at both ends (unlike the Gaussian-input dispersion, which tends to $\tfrac12\log^2e$). The SNRs are $p\,g_\rP$ and $a^2g_{\rV,j}$ at Bob and $p\,E_\rP$ and $a^2E_{\rV,j}$ at the Eve coalitions.

\emph{Multiwire PLC.} Following \cite{silva2025,jani2020}, branch power gains are correlated log-normal: with independent standard normals $\nu_0,\nu_m,\nu_{m,k}$, $\Theta_{m,k}=\sqrt{\rho_g}\nu_0+\sqrt{\rho_n}\nu_m+\sqrt{1-\rho_g-\rho_n}\,\nu_{m,k}$ and $G_{m,k}=\exp(-s^2/2+s\Theta_{m,k})$. A common impulse indicator $I_0\sim{\rm Bern}(p_0)$ and site indicators $I_m\sim{\rm Bern}(p_1)$, constant over a frame, give noise variance $v_m=1+\Gamma(I_0+I_m)$ \cite{ahiadormey2021}; holding the impulse state over a frame reflects the bursty nature of impulsive noise \cite{korki2016tcom}. With maximal-ratio combining within a site and site selection, $g_\rP=\max_m\sum_kG_{m,k}/v_m$. Eve's wired tap and radiated receiver, $\ell\in\{1,2\}$, have gains $\beta_\ell\exp(-s_E^2/2+s_E\Theta_{E,\ell})$ with $\Theta_{E,\ell}=\sqrt{\rho_E}\nu_0+\sqrt{1-\rho_E}\nu_{E,\ell}$, noise variances $1+\Gamma(I_0+I_{E,\ell})$ and $E_\rP=\sum_\ell G_{E,\ell}/v_{E,\ell}$. Eve shares $\nu_0$ with the legitimate branches, so $S$ is informative about $E_\rP$.
\begin{lemma}[Scale family]\label{lem:scale}
Let $D_K=1-\rho_g-\rho_n+K\rho_n$, $v_0=(1+\rho_gMK/D_K)^{-1}$ and $\mu(S)=v_0\sqrt{\rho_g}D_K^{-1}\sum_{m,k}\Theta_{m,k}$. Then $\nu_0\mid S\sim\mathcal N(\mu(S),v_0)$ and $E_\rP\mid S\stackrel{d}{=}e^{s_E\sqrt{\rho_E}\,\mu(S)}E_0^{(I_0)}$, where the laws of $E_0^{(i)}$, $i\in\{0,1\}$, do not depend on $S$.
\end{lemma}
\begin{IEEEproof}
The posterior follows by inverting the site covariance $(1-\rho_g-\rho_n)\bm I+\rho_n\bm 1\bm 1^T$. Writing $\nu_0=\mu(S)+\sqrt{v_0}\,\xi$ with $\xi\sim\mathcal N(0,1)$ independent of $S$ factors $e^{s_E\sqrt{\rho_E}\mu(S)}$ out of both Eve gains; the rest involves only $\xi$, $\nu_{E,\ell}$, $I_{E,\ell}$ and the known $I_0$.
\end{IEEEproof}
Every conditional quantile of $E_\rP$ is thus a state-dependent scale times a quantile of one of two base laws, tabulated once offline; in dB, the state enters as a shift.

\emph{VLC.} For LED $j$ and a receiver at distance $d$ with irradiance angle $\phi$ and incidence angle $\psi$, the LOS gain is $h=\frac{(m_L+1)A_{\rm pd}}{2\pi d^2}\cos^{m_L}\!\phi\cos\psi\frac{n_c^2}{\sin^2\Psi}\ind_{\{\psi\le\Psi\}}$ \cite{komine2004}, with $m_L=-\ln2/\ln\cos\phi_{1/2}$. With responsivity $R_p$ and noise standard deviation $\sigma_\rV$, $g_{\rV,j}=(R_ph_{j,B}/\sigma_\rV)^2$ and $E_{\rV,j}=\sum_{e=1}^{J_E}(R_ph_{j,e}/\sigma_\rV)^2$.

These component models are consistent with measurements: log-normal in-home PLC gains \cite{galli2011,tonello2014} and cascaded PLC--VLC responses \cite{nlom2018}. So is the threat: PLC signals leak through commercial LED bulbs \cite{yaacoub2022}, and a wireless device near unshielded cables overhears PLC with a high secrecy-outage probability in measured houses \cite{camponogara2020sj}. Our parameters follow \cite{silva2025,jani2020} and are not fitted to such data, and Eve's joint law remains synthetic, since no measurements of an eavesdropper's channels are publicly available.

\section{Secrecy Outage, Coding, and Ambiguity}\label{sec:qualification}
\subsection{Coding Event}
Fix thresholds $x_\rP,x_\rV\ge0$ on Eve's coefficients. The secrecy-outage event \cite{zhou2011} is
\begin{equation}
\Out=\{E_\rP>x_\rP\}\cup\{E_{\rV,j}>x_\rV\};
\label{eq:C}
\end{equation}
outside $\Out$ the codes below are secure; inside it secrecy is not guaranteed, though not necessarily lost. In the asymptotic design, with a margin $\kappa>0$, the code parameters are \emph{admissible} if
\begin{equation}
\begin{aligned}
d_\rP&\ge\J(px_\rP)+\kappa, & R/\tau+d_\rP&\le\J(pg_\rP)-\kappa,\\
d_\rV&\ge\J(a^2x_\rV)+\kappa, & \tfrac{R}{1-\tau}+d_\rV&\le\J(a^2g_{\rV,j})-\kappa.
\end{aligned}
\label{eq:rates}
\end{equation}
\begin{proposition}[Per-hop coding]\label{prop:coding}
Under \eqref{eq:rates}, there are codes with uniform binary inputs, chosen without knowledge of Eve's realized coefficient, whose legitimate error and leakage $I(W;Z_h^{n_h})$ vanish as $n\to\infty$ simultaneously for every $E_h\le x_h$.
\end{proposition}
\begin{lemma}[Two-hop leakage]\label{lem:composition}
If the encoders use independent private randomness, Eve's noises on the two hops are independent and the relay output depends on the first hop only through $\hat W$, then $I(W;Z_\rP,Z_\rV)\le I(W;Z_\rP)+I(W;\tilde Z_\rV)+h_2(p_n)+p_nnR$, where $\tilde Z_\rV$ is Eve's second-hop observation for an error-free relay, $p_n$ is the relay error probability, and $h_2$ is the binary entropy.
\end{lemma}
A coalition's vector observation reduces to a scalar sufficient statistic, binary-input Gaussian channels are degraded in the SNR, so a code secure against the threshold channel is secure against every weaker one (the degraded compound setting of \cite{liang2009}), and resolvability gives strong secrecy \cite{bloch2013}; the proofs are in the supplement. Hop SNRs are \emph{not} added, because the codewords are independently re-encoded \cite{zheng2015,liu2016}; fresh randomness is essential. In the asymptotic design, $\kappa$ is a free implementation margin; Section~\ref{sec:fbl} replaces it by back-offs derived from the blocklength.

\subsection{Marginal Ambiguity}
A class $\mathcal M_h(S)$ of laws for Eve's coefficient on hop $h$ enters the design only through its worst-case exceedance and threshold,
\begin{equation}
\begin{aligned}\bar u_h(x)&=\textstyle\sup_{F\in\mathcal M_h}[1-F(x)],\\ Q_h(u)&=\inf\{x\ge0:\bar u_h(x)\le u\}.\end{aligned}
\label{eq:Q}
\end{equation}
$\bar u_h$ is nonincreasing and right-continuous, so $\bar u_h(Q_h(u))\le u$. We consider the following classes, each the union over a library of $n_L$ threat laws $\widehat F_{h,\ell}$ (for PLC the two scaled base laws of Lemma~\ref{lem:scale}; for VLC coalition-position laws per LED) of a neighborhood of each law.

\emph{(K) Kolmogorov envelope.} All laws with $F_h\ge\Fl_h$, where
\begin{equation}
\Fl_h(x)=\begin{cases}\big[\min_\ell\widehat F_{h,\ell}(x)-\eta_h\big]^+,&x<\bar x_h,\\ 1,&x\ge\bar x_h,\end{cases}
\label{eq:envelope}
\end{equation}
$\eta_h=\varrho_h+\alpha_h$ with sampling radius $\alpha_h$ (Section~\ref{sec:search}), declared model radius $\varrho_h$, and a verified support bound $\bar x_h\le\infty$. Then
\begin{equation}
Q_h(u)=\min\big\{\max_\ell\widehat F_{h,\ell}^{-1}(1-u+\eta_h),\ \bar x_h\big\},
\label{eq:empquant}
\end{equation}
with $+\infty$ for levels above one. This is a one-sided probability box \cite{williamson1990}.

\emph{(G) Gain margin.} Every library law with Eve's coefficient scaled by up to $\Delta$\,dB, i.e., a Wasserstein-$\infty$ ball in dB: \eqref{eq:empquant} with $\eta_h=\alpha_h$, multiplied by $10^{\Delta/10}$.

\emph{(W$_p$) Wasserstein in dB.} All laws whose dB coefficient $L=10\log_{10}E$ is within $r$ of a library law in the $p$-Wasserstein distance with cost $|\ell-\ell'|^p$, $p\ge1$; for $p=1$, a mean absolute calibration error of at most $r$\,dB.

\emph{(TV), (KL) Divergence balls.} A total-variation ball of radius $r$ gives $\bar u_h=\min\{1,\max_\ell[1-\widehat F_{h,\ell}]+r\}$, i.e., class (K); for a Kullback--Leibler ball, by data processing, $\bar u_h$ is the largest $q$ with binary divergence $d(q\|1-\widehat F_{h,\ell}(x))\le r$.

\emph{(M) Moments.} All laws with a library law's mean $\mu_\ell$ and standard deviation $\sigma_\ell$; Cantelli's inequality, attained by a two-point law, gives $Q_h(u)=\max_\ell\mu_\ell+\sigma_\ell\sqrt{(1-u)/u}$.

\begin{proposition}[Wasserstein thresholds]\label{prop:w1}
Let $P$ be a law of $L$ with quantile function $F_L^{-1}$ and $\mathcal B_r^p(P)$ its $p$-Wasserstein ball of radius $r$\,dB. For $u\in(0,1)$ let $\varphi_u^p(t)=\int_{1-u}^1([t-F_L^{-1}(w)]^+)^p\,dw$.
\begin{enumerate}
\item[(i)] $\sup_{Q\in\mathcal B_r^p(P)}Q(L>t)\le u$ if and only if $\varphi_u^p(t)\ge r^p$; the threshold in dB is $t_r(u)=\min\{t:\varphi_u^p(t)\ge r^p\}$.
\item[(ii)] $t_r(u)\ge F_L^{-1}(1-u)+ru^{-1/p}$, and for $p=1$, $t_r(u)\le\mathrm{CVaR}_u(L)+r/u$ with $\mathrm{CVaR}_u(L)=u^{-1}\int_{1-u}^1F_L^{-1}(w)\,dw$.
\item[(iii)] If $P$ is known through $\widehat P$ with $\sup|\widehat F_L-F_L|\le\alpha$, then $t_r(u)$ computed from $\widehat P$ at level $u-\alpha$ is valid for every law in $\mathcal B_r^p(P)$.
\end{enumerate}
\end{proposition}
For $p=1$, (i)--(ii) restate the Wasserstein--CVaR equivalence \cite{xie2021,chen2023orl} for a single threshold. Part (ii) is the price of describing calibration error by an average: the adversary may concentrate the transport budget on the top $u$ of the mass, so a $0.1$\,dB mean error costs at least $1$\,dB of threshold at $u=0.1$ ($0.32$\,dB for $p=2$), whereas a gain margin of $r$\,dB costs exactly $r$. For the scale family of Lemma~\ref{lem:scale}, the state shifts $L$, so $t_r(u)$ is computed once per base law.

\subsection{Dependence Ambiguity}
The cross-hop dependence is restricted only through a copula $C_L$: admissible joint laws have marginals in the classes above and a copula $C\ge C_L$ pointwise. Examples are $C_L=W$ ($W(s,t)=[s+t-1]^+$, no knowledge), $C_\theta=\theta\Pi+(1-\theta)W$ with $\Pi(s,t)=st$ (dependence-knowledge parameter $\theta$; $\theta=1$ admits exactly the positively quadrant dependent copulas, including independence), and a fully known copula such as the Gaussian copula with correlation $\rho_c$ or the FGM copula $st[1+\alpha_c(1-s)(1-t)]$. Write $\Chat_L(u,v)=u+v-1+C_L(1-u,1-v)$ for the joint exceedance probability under $C_L$.

\begin{theorem}[Worst-case secrecy outage]\label{thm:frechet}
Let $u=\bar u_\rP(x_\rP)$ and $v=\bar u_{\rV,j}(x_\rV)$. Then
\begin{equation}
\sup Q(\Out\mid S)=u+v-\Chat_L(u,v),
\label{eq:frechet}
\end{equation}
the supremum taken over the admissible joint laws. For $C_\theta$ and $u+v\le1$ this equals $u+v-\theta uv$.
\end{theorem}
For $C_L=W$ this is the union bound, whose sharpness is classical \cite{nelsen2006,besser2021}. In general, it is the bivariate case of the improved Fr\'echet bound \cite{tankov2011,lux2017}: for the lower-orthant event $\Out^c$, the bound $C_L$ itself is attained, which need not hold for other sets \cite{bartl2022}; the proof (Appendix~\ref{app:frechet}) adds monotonicity in the marginals and approach within the class. The map $v\mapsto u+v-\Chat_L(u,v)$ is continuous and nondecreasing, because copulas are $1$-Lipschitz, so for $\epsilon\in(0,\tfrac12]$ the largest optical risk compatible with PLC risk $u$,
\begin{equation}
v_L(u)=\max\{v\in[0,\epsilon]:u+v-\Chat_L(u,v)\le\epsilon\},
\label{eq:vtheta}
\end{equation}
exists and is nonincreasing; $v_{C_\theta}(u)=(\epsilon-u)/(1-\theta u)$.

For each state the controller solves
\begin{equation}
\begin{aligned}
\text{(P1)}\ \max\ & R\quad\text{over }R,d_\rP,d_\rV,\tau,p,a,j,x_\rP,x_\rV\\
\text{s.t.}\ \, & \eqref{eq:rates},\ \ \sup Q(\Out\mid S)\le\epsilon,\\
& p\in\Pcal,\ a\in\Acal,\ j\le N,\ 0<\tau<1,
\end{aligned}
\label{eq:P1}
\end{equation}
and transmits only if the optimum $\Rstar(S;\epsilon)$ is positive. (P1) is mixed-integer and nonconvex: $\J$ is neither convex nor concave in power, the outage constraint involves step functions, and the variables are coupled through $\tau$ and $j$.

\section{The Robust Joint Frontier}\label{sec:frontier}
Define the per-hop secrecy-rate frontiers
\begin{align}
\cP(u)&=\max_{p\in\Pcal}\pos{\J(pg_\rP)-\J(pQ_\rP(u))-2\kappa},\label{eq:CP}\\
\cV(v)&=\max_{j,\,a\in\Acal}\pos{\J(a^2g_{\rV,j})-\J(a^2Q_{\rV,j}(v))-2\kappa},\label{eq:CV}
\end{align}
with $\J(\infty)=1$; both are nondecreasing in the risk.

\begin{theorem}[Robust joint frontier]\label{thm:frontier}
The optimal value of (P1) is
\begin{equation}
\Rstar(S;\epsilon)=\max_{0\le u\le\epsilon}\HH\big(\cP(u),\cV(v_L(u))\big).
\label{eq:frontier}
\end{equation}
At a maximizer $u^\star$ with $c_\rP=\cP(u^\star)$, $c_\rV=\cV(v_L(u^\star))$ and maximizing $(p^\star,a^\star,j^\star)$, an optimal action is $\tau^\star=c_\rV/(c_\rP+c_\rV)$, $x_h^\star=Q_h$ and $d_h^\star=\J(w_hQ_h)+\kappa$, with $(w_\rP,w_\rV)=(p^\star,a^{\star2})$, $Q_\rP=Q_\rP(u^\star)$ and $Q_\rV=Q_{\rV,j^\star}(v_L(u^\star))$.
\end{theorem}
Only the scalar split $u$ remains; randomization rates, time split, and the joint enumeration of powers are eliminated. Because powers are peak-limited per use, each hop is maximized separately and $\max_\tau\min\{\tau x,(1-\tau)y\}=\HH(x,y)$ is the familiar time-shared DF expression; an average-energy constraint coupling $p$, $a$ and $\tau$ would break this and is left open. Frontiers are maximized over power, not evaluated at the cap, because a larger power can saturate both binary receivers toward one bit \cite{raghava2010}. With unequal symbol rates $f_\rP,f_\rV$ and $\tau$ a share of frame time, the bit rate is $\HH(f_\rP\cP,f_\rV\cV)$.

\begin{corollary}[Value of dependence knowledge]\label{cor:dep}
Let $\Rstar_{L}$ denote \eqref{eq:frontier} for the lower bound $C_L$. Then $\Rstar_L$ is nondecreasing in $C_L$ (pointwise), and for every copula lower bound, including a fully known copula,
\begin{equation}
\Rstar_W\le\Rstar_L\le\Rstar_M=\HH\big(\cP(\epsilon),\cV(\epsilon)\big),
\label{eq:depbound}
\end{equation}
where $M(s,t)=\min\{s,t\}$ is the comonotone copula.
\end{corollary}
The value of any dependence knowledge is thus bounded by $\Rstar_M-\Rstar_W$, which needs only the marginal classes: if the bound is small, estimating the dependence is not worthwhile. Dependence that is negative in the joint tail ($\Chat(u,v)\le uv$ near the origin, e.g., a Gaussian copula with $\rho_c<0$) makes $\Rstar_C$ close to $\Rstar_W$, whereas a design that assumes independence then exceeds its constraint by up to $\epsilon^2/4$ (Section~\ref{sec:results}-F).

\begin{corollary}[Guarantee floor and LED selection]\label{cor:floor}
(i) If $Q_h(w)=\infty$ for $w<w_h^\circ$ (for class (K) without a support bound $w_h^\circ=\eta_h$; with a bound $w_h^\circ=0$), then $\Rstar=0$ for every $S$ whenever $\epsilon<w_\rP^\circ+w_\rV^\circ-\Chat_L(w_\rP^\circ,w_\rV^\circ)$. (ii) LED $j$ dominates LED $k$ if $g_{\rV,j}\ge g_{\rV,k}$ and $Q_{\rV,j}\le Q_{\rV,k}$ on $[0,\epsilon]$; with identical Eve envelopes the strongest-Bob LED is optimal.
\end{corollary}
Part (i) is a property of the guarantee, not of physics: a verified support bound removes that hop's term. By (ii), spatial asymmetry of the threat is necessary for secrecy-aware LED selection to help. For a fixed split, the LED ranking does not depend on $g_\rP$, but the maximizing split does, so a PLC-only change can alter the optimal LED; the supplement gives a certified example, which is rare in our geometry.

\section{Finite-Blocklength Frontier}\label{sec:fbl}
Frames are finite, so the margin $\kappa$ should come from the blocklength. Let a hop use $m$ channel uses, require decoding error at most $\epsilon_r$ at the legitimate receiver and leakage at most $\delta$ in total variation, $d_{\rm TV}(P_{WZ},P_WP_Z)\le\delta$, the metric of \cite{yang2019}.

Let $B(\gamma_b,\gamma_e)=\sqrt{V(\gamma_b)}\,Q^{-1}(\epsilon_r)+\sqrt{V(\gamma_e)}\,Q^{-1}(\delta)$.
\begin{proposition}[Per-hop normal approximation]\label{prop:fblhop}
For legitimate SNR $\gamma_b$ and Eve threshold SNR $\gamma_e$, there are codes with uniform binary inputs, error at most $\epsilon_r$ and leakage at most $\delta$ against every Eve SNR $\gamma\le\gamma_e$, at rate
\begin{equation}
R_m=\J(\gamma_b)-\J(\gamma_e)-\frac{B(\gamma_b,\gamma_e)}{\sqrt m}+O\Big(\frac{\log m}{m}\Big).
\label{eq:fblhop}
\end{equation}
\end{proposition}
This is the second-order achievability bound of \cite[Th.~13]{yang2019} (see also \cite{tan2012}) for the binary-input pair, whose uniform input is optimal because the channels are symmetric and degraded; secrecy against weaker Eves follows from data processing for total variation. As is customary \cite{polyanskiy2010}, we drop the $O(\log m/m)$ term and use \eqref{eq:fblhop} as an approximation. Because $V$ vanishes at high SNR, $\J(\gamma)+\sqrt{V(\gamma)/m}\,Q^{-1}(\delta)$ is not monotone there; it then exceeds one bit, where the rate is zero, so the frontiers below remain monotone in the risk.

\begin{lemma}[Finite-length composition]\label{lem:tv}
Under the assumptions of Lemma~\ref{lem:composition}, if the hops have errors $\epsilon_\rP,\epsilon_\rV$ and leakages $\delta_\rP,\delta_\rV$, the end-to-end error is at most $\epsilon_\rP+\epsilon_\rV$ and $d_{\rm TV}(P_{WZ_\rP Z_\rV},P_WP_{Z_\rP Z_\rV})\le2(\delta_\rP+\delta_\rV+\epsilon_\rP)$.
\end{lemma}
With $\epsilon_r=\delta=10^{-3}$ per hop, the link therefore has error at most $0.2\%$ and total-variation leakage at most $0.6\%$ outside $\Out$; by the continuity of entropy, this also bounds the mutual-information leakage of Lemma~\ref{lem:composition} by $O(\delta' nR+\delta'\log(1/\delta'))$ with $\delta'=0.006$. Define the length-$m$ frontiers
\begin{equation}
\cP(u;m)=\max_{p\in\Pcal}\Big[\J(pg_\rP)-\J(pq)-\frac{B(pg_\rP,pq)}{\sqrt m}\Big]^+,
\label{eq:CPm}
\end{equation}
with $q=Q_\rP(u)$,
and $\cV(v;m)$ likewise with $\max_{j,a}$.

\begin{theorem}[Approximate finite-blocklength frontier]\label{thm:fbl}
If each hop of length $m$ supports exactly the rates allowed by \eqref{eq:fblhop} without the $O(\log m/m)$ term, the largest rate with end-to-end guarantees as in Lemma~\ref{lem:tv} and worst-case outage at most $\epsilon$ is
\begin{equation}
\begin{aligned}\Rstar_n=\max_{u\le\epsilon}\,\max_{0<\tau<1}\min\big\{&\tau\cP(u;\tau n),\\&(1-\tau)\cV(v_L(u);(1-\tau)n)\big\}.\end{aligned}
\label{eq:fblfrontier}
\end{equation}
For each $u$, $\tau\mapsto\tau\cP(u;\tau n)$ is nondecreasing and $\tau\mapsto(1-\tau)\cV(\cdot;(1-\tau)n)$ nonincreasing, so the inner maximum is attained where the two cross.
\end{theorem}
The decoupling of Theorem~\ref{thm:frontier} is lost: the per-hop rates now depend on the time share. The second-order behavior is explicit.
\begin{corollary}[Second-order loss]\label{cor:second}
Fix powers and an LED with per-hop gaps $A_h=\J(\gamma_{b,h})-\J(\gamma_{e,h})>0$ and dispersion terms $B_h=B(\gamma_{b,h},\gamma_{e,h})$, and let $\tau_\infty=A_\rV/(A_\rP+A_\rV)$, $\bar\tau_\infty=1-\tau_\infty$. Then the crossing rate is
\begin{equation}
R_n=\HH(A_\rP,A_\rV)-\frac{\tau_\infty^{3/2}B_\rP+\bar\tau_\infty^{3/2}B_\rV}{\sqrt n}+O(n^{-1}),
\label{eq:second}
\end{equation}
and the optimal share moves by $[B_\rP\sqrt{\tau_\infty}-B_\rV\sqrt{\bar\tau_\infty}]/[(A_\rP+A_\rV)\sqrt n]+O(1/n)$.
\end{corollary}
Each hop's dispersion is weighted by its time share to the power $3/2$, and the share moves toward the hop whose code pays more dispersion. The back-off $B_h$ depends on Eve's threshold SNR through the leakage term $\sqrt{V(\gamma_{e,h})}Q^{-1}(\delta)$ but does not shrink with the gap $A_h$; a robust design, whose higher thresholds leave smaller gaps, therefore has a larger relative loss $B_h/(A_h\sqrt n)$ than a genie (Section~\ref{sec:results}-E).

\emph{Accuracy.} Theorem~\ref{thm:fbl} is an approximation, not an achievability statement. We compared \eqref{eq:fblhop} with a rigorous random-coding bound (dependence-testing reliability, soft-covering leakage \cite{cuff2013}, Monte Carlo) at the quartiles of the per-hop gap of admitted frames (supplement, Table~S-II). At the median PLC gap, the normal approximation gives $\ValNaQuarter$ against a rigorous $\ValRigQuarter$ bits per use at $m=256$, and $\ValNaK$ against $\ValRigK$ at $m=1024$; on the VLC hop, whose gaps are smaller, both are negative at the lower quartiles below $m\approx10^3$. Results at $n=10^3$ are therefore upper estimates; at $n=10^4$ the approximation is close.

\section{Certified Search and Sampling Error}\label{sec:search}
By Lemma~\ref{lem:scale}, for class (K) $Q_\rP(u\mid S)$ is a state-dependent scale times the $\lceil n_\rP(1-u+\eta_\rP)\rceil$-th order statistic of a base sample of size $n_\rP$, which changes only on $\Lambda=(\{0,\epsilon\}\cup\{1+\eta_\rP-k/n_\rP\})\cap[0,\epsilon]$; for the tabulated classes (G), (W), (M), $\Lambda$ is the tabulation grid, on which thresholds are rounded up.

\begin{proposition}[Lattice sufficiency and bracket]\label{prop:lattice}
(i) The maximum in \eqref{eq:frontier} is attained on $\Lambda$; optical jumps need not be added. (ii) For $0\le l\le u\le r\le\epsilon$, $\HH(\cP(u),\cV(v_L(u)))\le\HH(\cP(r),\cV(v_L(l)))$. (iii) Branch and bound over $\Lambda$ that discards intervals without interior points or with bound (ii) at most the incumbent plus $\zeta\ge0$ terminates after at most $|\Lambda|$ evaluations with a $\zeta$-optimal value.
\end{proposition}
The same bracket holds for \eqref{eq:fblfrontier} with the inner crossing evaluated at $(\cP(r;\cdot),\cV(v_L(l);\cdot))$; the finite-length solver bisects $\tau$ for every grid point and LED and refines the cells with the largest bound until the bracket is below $\zeta$.

\begin{algorithm}[t]
\caption{Risk-Frontier Refinement (RFR)}\label{alg:rfr}
\begin{algorithmic}[1]
\Require State $S$; sorted base and library samples; $\epsilon$, $v_L$, class parameters, $\kappa$ or $(n,\epsilon_r,\delta)$, $\Pcal,\Acal$; tolerance $\zeta$
\State Scale $c\gets e^{s_E\sqrt{\rho_E}\mu(S)}$; candidate set $\Lambda=\{b_1<\dots<b_m\}$
\State $\textsc{Eval}(u)$: thresholds $Q_\rP(u)$, $Q_{\rV,j}(v_L(u))$ by indexing; value $\HH(\cP,\cV)$ (or the $\tau$-crossing of \eqref{eq:fblfrontier}) and maximizers
\State Evaluate a warm-start grid; incumbent $\underline R$; push $[1,m]$ with bound $\HH(\cP(b_m),\cV(v_L(b_1)))$
\While{top bound $-\underline R>\zeta$}
\State Pop $[i,k]$; evaluate $b_{\lfloor(i+k)/2\rfloor}$; update $\underline R$; push halves with interior points and bounds above $\underline R$
\EndWhile
\State Restore $\tau^\star,d_\rP^\star,d_\rV^\star$; transmit iff $\underline R>0$
\end{algorithmic}
\end{algorithm}

Each evaluation costs index lookups and $O(|\Pcal|+N|\Acal|)$ table lookups of $\J$ and $V$; nothing is sampled per state.

\emph{Sampling error.} Library CDFs are obtained by Monte Carlo sampling of declared laws. With two PLC base laws of $n_\rP$ samples and $n_L$ optical laws for each of $N$ LEDs with $n_\rV$ samples, let $\alpha_\rP=\sqrt{\ln(4/\delta_\rP)/(2n_\rP)}$ and $\alpha_\rV=\sqrt{\ln(2n_LN/\delta_\rV)/(2n_\rV)}$.
\begin{proposition}[Selection-safe envelopes]\label{prop:dkw}
With probability at least $1-\delta_\rP-\delta_\rV$ over the offline sampling, every empirical CDF is uniformly within $\alpha_h$ of its law; on this event every class above, built with $\alpha_h$ as in \eqref{eq:envelope} or Proposition~\ref{prop:w1}(iii), contains the declared laws for all states, LEDs, and thresholds, hence for any action selected from the same samples.
\end{proposition}
This is the Dvoretzky--Kiefer--Wolfowitz inequality with Massart's constant \cite{massart1990} and a union bound. Because the PLC samples are drawn once, no bound over the number of states is needed. It controls numerical error only; the model radii carry the genuine uncertainty. Let $U=\ind_{\{R>0\}}$, the offered rate $\Rb=\E[RU]$ (averaged over all frames, idle ones included), the secrecy throughput $\Rb_q=\E[RU\ind_{\Out^c}]$ and the outage frequency $P_{\rm out}=\Prb(\Out\mid U=1)$. For true laws in the class and on the event of Proposition~\ref{prop:dkw}, $\Rb_q\ge(1-\epsilon)\Rb$ and $P_{\rm out}\le\epsilon$.

\section{Numerical Results}\label{sec:results}
\subsection{Scenario and Protocol}
\begin{table}[t]
\caption{Main synthetic scenario}
\label{tab:parameters}
\centering\footnotesize
\begin{tabular}{@{}p{.43\columnwidth}p{.50\columnwidth}@{}}
\toprule
Parameter & Value\\\midrule
$M,K,N,J_E$ & $2,3,5,2$\\
$s,s_E;\ \rho_g,\rho_n,\rho_E$ & $0.9,0.9;\ 0.25,0.25,0.45$\\
$p_0,p_1;\ \Gamma;\ \beta_1,\beta_2$ & $0.06,0.04;\ 15;\ 0.12,0.035$\\
Room; LED/receiver height & $6\times6$ m; $3/0.85$ m\\
LED $(x,y)$ [m] & $(0,0),(\pm2,0),(0,\pm2)$\\
$A_{\rm pd},R_p,\sigma_\rV$ & $10^{-4}$ m$^2$, $0.5$ A/W, $0.5\,\mu$A\\
$\phi_{1/2},\Psi,n_c$ & $60^\circ,70^\circ,1.5$\\
$P_{\rm dc},P_{\rm pk},\max\Acal;\ \max\Pcal$ & $0.5,1,0.25$ W; $2$ (normalized)\\
$\epsilon$; $\varrho_h$; $\theta$; $\kappa$ & $0.20$; $0.005$; $0$; $0.01$ (asymptotic)\\
Finite length & $\epsilon_r=\delta=10^{-3}$ per hop\\
Offline samples & $n_\rP=2^{20}$, $n_\rV=10^5$, $n_L=5$\\
Confidence & $\delta_\rP=\delta_\rV=0.005$\\
Frames (independent seeds) & test $20\,000$; sensitivity $4000$\\
Search tolerance $\zeta$ & $2\times10^{-4}$ bits/use\\
\bottomrule
\end{tabular}
\end{table}

Table~\ref{tab:parameters} lists the scenario. Bob is uniformly located with a tilt drawn from a normal law (mean $15^\circ$, scale $8^\circ$, truncated to $[0^\circ,60^\circ]$) and a uniform azimuth; Eves are upright with Bob's hardware. The \emph{local} optical library has three coalition laws: each Eve is, with probability $0.7$, uniform in an east rectangle $[1,3]\times[-2,2]$\,m and otherwise uniform in the room; the same with rectangle $[0.5,2.5]\times[-1.5,2.5]$\,m; and the east rectangle with probability $0.5$. The \emph{wide} library adds a mirrored west hotspot and a uniform law. Then $\alpha_\rP=\AlphaP$, $\alpha_\rV=\AlphaV$, $\eta_\rP=\EtaP$, $\eta_\rV=\EtaV$, and the floor of Corollary~\ref{cor:floor} for class (K) is $\Floor$. Held-out Eves are drawn from an equal mixture of the local laws with independent seeds. Tables~\ref{tab:main}--\ref{tab:amb} use the $20\,000$ \emph{test frames} with $\kappa=0.01$; Table~\ref{tab:shap}, the finite-length, copula, and coupled-Eve studies and Fig.~\ref{fig:copula} use $4000$ independent \emph{sensitivity frames} with $\kappa=0$ or derived back-offs, so absolute rates differ between the two sets; the protected-zone study (Table~\ref{tab:ac}, Fig.~\ref{fig:eps}) has its own $4000$ frames. Every percentage is a relative change in the offered rate with respect to the reference named with it. No realized Eve channel enters any policy. Means carry normal $95\%$ intervals and outage frequencies Wilson intervals; percentages are computed from unrounded data.

\emph{Policies.} RFR solves (P1) by Algorithm~\ref{alg:rfr} with class (K) and $\theta=0$. \emph{Ablations:} EQ-RISK fixes $u=\epsilon/2$; HALF-TIME fixes $\tau=1/2$; BOB-AP uses the LED with the strongest $g_{\rV,j}$; MEAN-GAP uses the LED maximizing the expected positive binary information gap, a principle-level adaptation of \cite{abumarshoud2021}; FULL-POWER forces both caps; FIXED-CODE uses one tuple $(R,d_\rP,d_\rV,\tau)=\FixedCode$ calibrated on separate frames. \emph{Other guarantees:} WIDE protects all five laws; $\theta{=}0.5$ and $\theta{=}1$ (positive quadrant dependence, PQD) assume those dependence classes. \emph{References without a robust guarantee:} NOMINAL trusts the first local law with $\varrho_h=0$; CDI-PROD is the known-CDI design with separate codebooks of \cite{zheng2015} transplanted to this channel (first local law exact, independent hops); GENIE knows Eve's realized coefficients. All adaptive policies are solved to the same tolerance.

\subsection{Main Comparison}
\begin{table}[t]
\caption{Comparison on 20\,000 held-out frames (local-law mixture, $\epsilon=0.20$). Rates in $10^{-2}$ bits per use with $95\%$ half-widths; admission and outage frequency (Wilson interval) in \%.}
\label{tab:main}
\centering\footnotesize\setlength{\tabcolsep}{1.2pt}
\begin{tabular}{@{}lrrrr@{}}\toprule
Policy & Adm. & $\Rb$ & $\Rb_q$ & $P_{\rm out}$\\\midrule
\multicolumn{5}{@{}l}{\emph{Ablations of RFR}}\\
FIXED-CODE & 19.9 & $1.99\pm0.06$ & $1.78\pm0.05$ & 10.5 [9.6,\,11.5] \\
EQ-RISK & 19.1 & $1.37\pm0.05$ & $1.16\pm0.04$ & 14.8 [13.7,\,16.0] \\
HALF-TIME & 42.1 & $3.95\pm0.08$ & $3.40\pm0.08$ & 13.8 [13.1,\,14.5] \\
FULL-POWER & 27.8 & $0.99\pm0.03$ & $0.84\pm0.03$ & 15.1 [14.1,\,16.0] \\
BOB-AP & 40.0 & $4.85\pm0.10$ & $4.16\pm0.10$ & 13.8 [13.0,\,14.5] \\
MEAN-GAP & 40.4 & $4.91\pm0.10$ & $4.22\pm0.10$ & 13.9 [13.1,\,14.6] \\
\addlinespace
\multicolumn{5}{@{}l}{\emph{Proposed}}\\
\textbf{RFR} ($\theta{=}0$) & 42.1 & $5.00\pm0.10$ & $4.30\pm0.10$ & 13.9 [13.1,\,14.6] \\
\addlinespace
\multicolumn{5}{@{}l}{\emph{Other guarantees}}\\
WIDE & 19.4 & $1.43\pm0.05$ & $1.28\pm0.05$ & 10.0 [9.1,\,11.0] \\
$\theta=0.5$ & 42.3 & $5.05\pm0.10$ & $4.34\pm0.10$ & 14.0 [13.3,\,14.7] \\
$\theta=1$ & 42.4 & $5.11\pm0.10$ & $4.38\pm0.10$ & 14.1 [13.4,\,14.9] \\
\addlinespace
\multicolumn{5}{@{}l}{\emph{No robust guarantee for the local class}}\\
NOMINAL & 60.9 & $10.96\pm0.15$ & $8.37\pm0.14$ & 23.9 [23.2,\,24.7] \\
CDI-PROD \cite{zheng2015} & 62.1 & $11.58\pm0.15$ & $8.70\pm0.15$ & 25.1 [24.3,\,25.9] \\
\addlinespace
GENIE & 81.5 & $22.84\pm0.21$ & same & 0 \\
\bottomrule\end{tabular}
\end{table}

RFR offers $\Rb=\RFRR$ bits per use averaged over all frames, i.e., $\RFRCond$ on the $\RFRAdm\%$ of frames it admits, and delivers $\Rb_q=\RFRTq$, above its guaranteed $(1-\epsilon)\Rb=\RFRGuar$, with outage frequency $\RFRPq\%$ (Table~\ref{tab:main}). Relative to FIXED-CODE, EQ-RISK, and HALF-TIME, it improves secrecy throughput by $\GainFixed\%$, $\GainEq\%$ and $\GainHalf\%$: adapting code rates, risk split, and time split is the dominant mechanism. LED selection adds $\GainBob\%$ over BOB-AP (paired $95\%$ interval $[\DiffBobLo,\DiffBobHi]\times10^{-4}$), as Corollary~\ref{cor:floor}(ii) is nearly active here. CDI-PROD offers $\CdiRatio$ times the rate of RFR, but its outage frequency is $\CdiPq\%$ on the mixture and $\CdiShiftPq\%$ on the shifted law, above the constraint; NOMINAL is similar ($\NomPq\%$). GENIE reaches $\GenieRatio$ times RFR.

\subsection{Tests That Can Fail}
\begin{table}[t]
\caption{Robust versus data-driven designs (test frames, $\epsilon=0.20$). Rate $\Rb$ in $10^{-2}$ bits per use; outages in \%.}
\label{tab:base}
\centering\footnotesize\setlength{\tabcolsep}{1.9pt}
\begin{tabular}{@{}lrrrrrrr@{}}\toprule
Design & $\Rb$ & Mix. & Law & Adv. & \multicolumn{2}{c}{State max} & Mirr.\\\cmidrule(lr){6-7}
&&&&& mix. & worst &\\\midrule
RFR (robust) & 5.00 & 13.9 & 15.4 & 17.9 & 15.9 & 18.3 & 39.5 \\
SCENARIO (pooled library) & 8.63 & 19.6 & 21.5 & 26.2 & 19.6 & 29.2 & 47.5 \\
TUNED-NOMINAL & 8.61 & 20.1 & 22.5 & 26.9 & 23.1 & 33.7 & 46.0 \\
RFR-TUNED & 8.70 & 19.9 & 22.2 & 26.1 & 24.1 & 25.9 & 47.7 \\
\bottomrule\end{tabular}
\end{table}

An outage frequency on a mixture of library laws says little about tightness, because the guarantee concerns the worst law in the class. Table~\ref{tab:base} therefore tests where the design could fail. It reports the offered rate and the outage on the local mixture, the largest outage over the three local laws, the outage under the adversary described next, the largest per-state outage probability under the mixture and under the worst library law, and the outage on the out-of-class mirrored law. \emph{Adversary:} in each test frame, Eve draws from the library law with the largest exceedance at the chosen thresholds, and her two coefficients are countermonotone, the extremal coupling admitted by $\theta=0$; fresh base and optical samples are used. RFR then reaches $\RfrAdv\%$, close to $\epsilon$; the remaining slack is the model radius, which this adversary does not use, and lattice rounding. \emph{Per state:} the outage probability given $S$, computed from fresh samples, is at most $\RfrStateMix\%$ under the mixture and $\RfrStateWorst\%$ under the worst library law, so no state violates the constraint.

\emph{Data-driven baselines.} SCENARIO treats the pooled library samples as the true optical law, an empirical-mixture design in the spirit of scenario optimization \cite{campi2008}; TUNED-NOMINAL trusts the first local law and RFR-TUNED is RFR, each run at an internal risk ($\TunedEpsNom$ and $\TunedEpsRfr$) tuned on the sensitivity frames so that its mixture outage is $\epsilon$. They offer $\BaseRatio$ and $\TunedRatio$ times the rate of RFR, but only by violating the constraint where it binds: for single in-class laws (up to $\ScenLaw\%$ for SCENARIO), under the adversary ($\ScenAdv\%$) and in individual states ($\NomStateFrac\%$ of admitted states exceed $\epsilon$ for TUNED-NOMINAL, up to $\NomStateMax\%$; $\TunedStateFrac\%$ for RFR-TUNED). RFR's rate is the price of meeting the constraint for every law in the class and every state, not only on average.

\emph{Is outage a loss of secrecy?} On RFR's outage frames under the mixture, the rate Eve's realized channel carries beyond the randomization, $[\J(w_hE_h)-d_h+\kappa]^+$ (larger hop), reaches the full message rate on $\LeakFull\%$ of them and stays below a tenth of it on only $\LeakSmall\%$, so outage is mostly a real loss.

\subsection{Which Ambiguity Set?}
\begin{table}[t]
\caption{Ambiguity sets calibrated to one declared error and tested against the worst-in-library adversary (test frames, $\epsilon=0.20$). Rate $\Rb$ in $10^{-2}$ bits per use; outages in \%.}
\label{tab:amb}
\centering\footnotesize\setlength{\tabcolsep}{2.0pt}
\begin{tabular}{@{}lrrrrrr@{}}\toprule
Set (radius) & $\Rb$ & None & Lapl. & Bias & Band & Heavy\\\midrule
(K) $\varrho=0.005$ & 5.00 & 17.9$^{\checkmark}$ & 18.0$^{\checkmark}$ & 18.4 & 19.5 & 18.0$^{\checkmark}$ \\
(K) $\varrho=0.0018$ & 5.32 & 18.6$^{\checkmark}$ & 18.7$^{\checkmark}$ & 19.1 & \textbf{20.2} & 18.8 \\
(G) $\Delta=0.30$\,dB & 4.90 & 17.7$^{\checkmark}$ & 17.5 & 18.1$^{\checkmark}$ & 19.1 & 17.6 \\
(TV) $0.041$ & 1.93 & 10.7$^{\checkmark}$ & 10.6$^{\checkmark}$ & 11.3 & 12.1 & 10.8$^{\checkmark}$ \\
(KL) $0.0061$ & 3.21 & 13.7$^{\checkmark}$ & 13.7$^{\checkmark}$ & 14.1 & 15.1 & 13.7$^{\checkmark}$ \\
(W$_2$) $0.14$\,dB & 3.16 & 13.7$^{\checkmark}$ & 13.5$^{\checkmark}$ & 13.9$^{\checkmark}$ & 14.8 & 13.6 \\
(W$_1$) $0.10$\,dB & 1.10 & 8.2$^{\checkmark}$ & 8.2$^{\checkmark}$ & 8.5$^{\checkmark}$ & 9.5$^{\checkmark}$ & 8.2$^{\checkmark}$ \\
(M) moments & 0.52 & 6.0$^{\checkmark}$ & 6.2 & 6.3 & 7.4 & 6.2 \\
\bottomrule\end{tabular}
\end{table}

Table~\ref{tab:amb} calibrates each set to certify one declared error, a Laplace dB error with mean absolute value $0.1$\,dB (the gain margin covers its $95\%$ quantile), with radii estimated on independent draws, and tests it against the adversary with no error, with the declared error, and with three other errors of the same mean absolute value: a $+0.1$\,dB bias, a band error of $+\LadderBandDb$\,dB on the top $30\%$ of each law, and a Student-$t_{2.5}$ error. In the table, a check mark means that the perturbed laws lie in the set, and bold marks an outage above $\epsilon$. Every set holds wherever it certifies the perturbed laws. The certified Kolmogorov radius $\LadderKcert$ is cheaper than the default, but fails when the same mean error is concentrated on the upper $30\%$ of each law ($\LadderKcertBand\%$), an error at Kolmogorov distance $\LadderBandKs$ that it does not certify. The W$_1$ ball certifies every family, since all have the same mean absolute value, and holds throughout, but costs $\LadderWoneLoss\%$ of the rate of the certified Kolmogorov set; W$_2$, KL and TV cost $\LadderWtwoLoss\%$, $\LadderKLLoss\%$ and $\LadderTVLoss\%$, and the moment set the most. A designer who can bound the error per quantile should therefore use a Kolmogorov radius or gain margin; one who can bound only its mean pays the Wasserstein price of Proposition~\ref{prop:w1}(ii).

\subsection{Price of Robustness and Finite Blocklength}
\begin{table}[t]
\caption{Rate-loss decomposition with Shapley attribution (sensitivity frames). Losses in \%.}
\label{tab:shap}
\centering\footnotesize\setlength{\tabcolsep}{1.2pt}
\begin{tabular}{@{}lrrrrr@{}}\toprule
Setting & Stat. & Rob. & Library & Radius & Dependence\\\midrule
Main, $\epsilon=0.2$ & 60 & 42 & 36.8$\pm$1.3 & 7.1$\pm$0.2 & 1.5$\pm$0.03 \\
Main, $\epsilon=0.1$ & 86 & 62 & 52.4$\pm$1.9 & 18.6$\pm$0.7 & 1.2$\pm$0.04 \\
Wide lib. & 60 & 82 & 79.6$\pm$1.3 & 8.1$\pm$0.3 & 1.6$\pm$0.03 \\
Seed 1 & 60 & 42 & 36.6$\pm$1.4 & 7.0$\pm$0.2 & 1.5$\pm$0.02 \\
Seed 2 & 60 & 42 & 37.0$\pm$1.2 & 7.0$\pm$0.2 & 1.5$\pm$0.02 \\
Zone, $\epsilon=0.05$ & 38 & 9 & 5.3$\pm$0.3 & 3.6$\pm$0.1 & 0.2$\pm$$<$0.01 \\
Zone, $\epsilon=0.02$ & 48 & 26 & 4.6$\pm$0.3 & 22.3$\pm$0.4 & 0.4$\pm$0.01 \\
\bottomrule\end{tabular}
\end{table}

Table~\ref{tab:shap} decomposes the gap to the genie on the sensitivity frames, with the asymptotic design and $\kappa=0$; losses are relative, with $95\%$ half-widths from $1000$ paired bootstrap resamples. Knowing Eve's law but not her realized channel costs $\ShStat\%$ of the genie rate; robustness (law known $\to$ RFR) a further $\ShRob\%$. With order-free Shapley attribution, covering the library costs $\ShLib\%$, the model radius $\ShRad\%$ and unknown dependence $\ShDep\%$. The split depends on the setting: at $\epsilon=0.1$ the radius costs $\ShRadTen\%$, with the wide library the library term is $\ShLibWide\%$, and across three independent library draws it ranges from $\ShLibSeedLo\%$ to $\ShLibSeedHi\%$. In the protected zone of Section~\ref{sec:results}-H, robustness costs only $\ZoneRob\%$ at $\epsilon=0.05$ but $\ZoneRobTwo\%$ at $\epsilon=0.02$, mostly through the radius ($\ZoneRadTwo\%$), which becomes a large fraction of a small budget. Dependence is the smallest term in every setting.

Finite length costs RFR $\LossFBLTk\%$ at $n=10^4$ and $\LossFBLOk\%$ at $n=10^3$ on the sensitivity frames, but the genie only $\LossFBLGenieOk\%$ at $n=10^3$ (supplement, Fig.~S-1): as Corollary~\ref{cor:second} predicts, robustness and finite length compound. In the protected zone at $\epsilon=0.05$, the losses are $\ZoneFblTk\%$ and $\ZoneFblOk\%$. The mean PLC time share moves from $\TauInf$ to $\TauOk$, and the margin $\kappa=0.01$ corresponds to $n\approx\KappaN$ channel uses, so it is optimistic for shorter frames. The value of dependence knowledge grows in relative terms but stays small: $\theta=1$ gains $\ThetaGainInf\%$, $\ThetaGainTk\%$ and $\ThetaGainOk\%$ at $n=\infty$, $10^4$ and $10^3$.

\subsection{Dependence}
\begin{figure}[t]
\centering\includegraphics[width=\columnwidth]{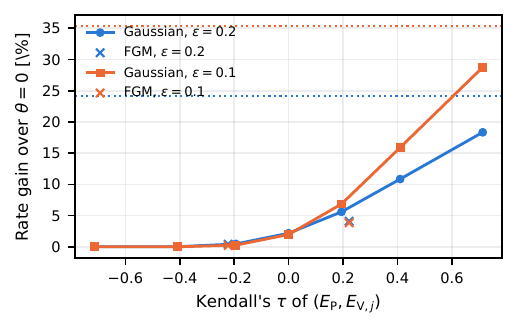}
\caption{Rate gain of a design that knows the copula of $(E_\rP,E_{\rV,j})$ over $\theta=0$ (sensitivity frames). Kendall's $\tau=0$ is independence ($\theta=1$); dotted lines: the comonotone bound of Corollary~\ref{cor:dep}.}
\label{fig:copula}
\end{figure}
In the simulator, Eve's two coefficients are conditionally independent given $S$ (fitted Kendall's $\tau$ between $\FitTau$ and $\pm\FitTauMax$ per LED), and independence is worth $\CopIndep\%$ over $\theta=0$. In Fig.~\ref{fig:copula}, strong negative dependence is worth nothing ($\CopNegNine\%$ for a Gaussian copula with $\rho_c=-0.9$): at the operating levels $u,v\le\epsilon$, its joint exceedance $\Chat(u,v)$ is practically zero, as for the countermonotone copula, so the design coincides with $\theta=0$. Positive dependence is worth $\CopPosSix\%$ and $\CopPosNine\%$ for $\rho_c=0.6$ and $0.9$, and no dependence knowledge can be worth more than the comonotone bound $\CopMax\%$ ($\CopMaxTen\%$ at $\epsilon=0.1$). Conversely, the $\theta=1$ design is unsafe under negative dependence: its worst-case outage over the envelope class reaches $\PqdWorst$.

\emph{Physically coupled eavesdropper.} Here Eve~1's position also sets the attenuation of the wired tap, $10^{-a\,d/10}$ for a Manhattan wiring distance $d$ from a distribution box at the east or west wall, $a\in\{0.75,2\}$\,dB/m, and the library is rebuilt from joint samples. Kendall's $\tau$ between $E_\rP$ and $E_{\rV,j}$ is then at most $\CoupTauWeak$ in magnitude at $0.75$\,dB/m and $\CoupTauStrong$ at $2$\,dB/m, of either sign depending on the LED, since the other observations dilute the wired tap; knowing the fitted Gaussian copula gains $\CoupGainLo$--$\CoupGainHi\%$ over $\theta=0$ ($\theta=1$ at most $\CoupThetaOneHi\%$), and all outages stay below $\CoupOutMax\%$. Unless positive dependence can be argued physically, $\theta=0$ is the safe choice at a cost of a few percent.

\subsection{Coverage and Assumptions}

Inside the declared class, including a tail shift that realizes the radii, RFR's outage stays at or below $\LocalMaxPq\%$ (supplement, Fig.~S-2). Outside it, the guarantee does not apply: RFR's outage is $\MirPq\%$ under the mirrored hotspot and $\UniPq\%$ under the uniform law, which WIDE covers at a $\WideCost\%$ lower rate. (A3) First-order wall reflections (reflectance $0.7$) raise RFR's outage from $\RFRPq\%$ to $\ReflPq\%$, within the unused slack here. (A4) If both Eves are within 1\,m of Bob, RFR's outage is $\NearPq\%$ and WIDE's $\NearWidePq\%$: the library is not conditioned on Bob's position, and the copula does not help because it only describes Eve's two hops. This is the main limitation of the threat model; covering it needs state-conditioned laws or a protected zone. (A2) With impulse indicators one coherence block old, outage rises from $\CurPq\%$ to $\StalePq\%$ and $\StaleUnrel\%$ of admitted frames exceed the legitimate mutual information, so imperfect noise-state knowledge needs its own margin.

\subsection{Small Outage Constraints and Access Control}
\begin{figure}[t]
\centering\includegraphics[width=\columnwidth]{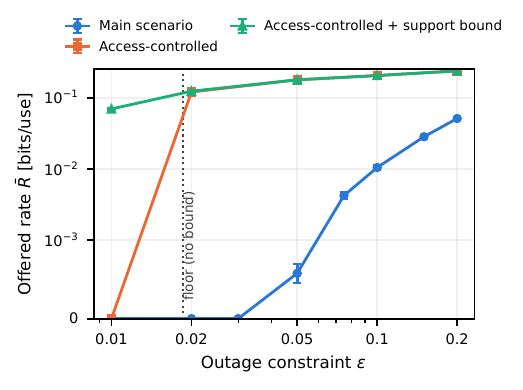}
\caption{Offered rate versus the outage constraint ($95\%$ intervals): main scenario, and access-controlled scenario without and with the verified support bound.}
\label{fig:eps}
\end{figure}
\begin{table}[t]
\caption{Access-controlled scenario (4\,000 frames; Eve at $x\ge1$\,m, Bob at $x<1$\,m): offered rate (bits per use) and observed outage (\%) without and with the verified support bound, and with the bound at frame lengths $n=10^4$ and $10^3$ ($\epsilon_r=\delta=10^{-3}$).}
\label{tab:ac}
\centering\footnotesize\setlength{\tabcolsep}{2.6pt}
\begin{tabular}{@{}rrrrrrr@{}}\toprule
& \multicolumn{2}{c}{No bound} & \multicolumn{2}{c}{Bound} & \multicolumn{2}{c}{Bound, finite $n$}\\\cmidrule(lr){2-3}\cmidrule(lr){4-5}\cmidrule(l){6-7}
$\epsilon$ & $\Rb$ & $P_{\rm out}$ & $\Rb$ & $P_{\rm out}$ & $10^4$ & $10^3$\\\midrule
0.01 & 0.000 & -- & 0.070 & 0.38 & 0.062 & 0.038 \\
0.02 & 0.121 & 0.17 & 0.124 & 0.44 & 0.109 & 0.068 \\
0.05 & 0.179 & 2.17 & 0.179 & 2.17 & 0.162 & 0.112 \\
0.1 & 0.206 & 6.09 & 0.206 & 6.09 & -- & -- \\
0.2 & 0.239 & 14.33 & 0.239 & 14.33 & -- & -- \\
\bottomrule\end{tabular}
\end{table}

In the main scenario, the rate at $\epsilon=0.05$ is a negligible $\MainRateFive$ bits per use, because an eavesdropper may stand anywhere, including under Bob's LED (Fig.~\ref{fig:eps}); small constraints need a restricted threat. In an \emph{access-controlled} scenario (a protected zone, as in \cite{zhao2023}), Eve's receivers are confined to a public zone $x\ge1$\,m and Bob to the staff side $x<1$\,m; the library holds three laws on the zone. This yields $\ACRateFive$ bits per use at $\epsilon=0.05$ and $\ACRateTwo$ at $\epsilon=0.02$ (Table~\ref{tab:ac}). Below the floor $\Floor$, the envelope certifies nothing; but confinement bounds the coalition coefficient of LED $j$ for any orientation by $\bar x_{\rV,j}$ (for the west LED $\ACBound$ times that of an upright receiver below an LED), and with this support bound $\epsilon=0.01$ gives $\ACRateOne$ bits per use ($\ACAdmOne\%$ admitted, outage $\ACPqOne\%$), and $\ACFblOneTk$ and $\ACFblOneOk$ at $n=10^4$ and $10^3$.

\subsection{Verification and Run Time}
An exhaustive scan of all $\LatticePts$ lattice points on $\ScanFrames$ admitted states lies inside every branch-and-bound bracket; the scan takes $\Scanms$\,ms and Algorithm~\ref{alg:rfr} $\BBms$\,ms per state (single-core NumPy). A direct enumeration gives $\EnumDirect$ against the frontier's $\EnumFrontier$, and the tables of $\J$ and $V$ agree with adaptive integration to \MIErr\ bits and $10^{-7}$. The finite-length solver with $n=\infty$ reproduces the lattice solver (largest final bracket $2.6\times10^{-4}$), and $\NTests$ unit tests cover all components. Further results are in the supplement.

\section{Conclusion}\label{sec:conclusion}
For a cascaded multiwire-PLC/multi-LED VLC link tapped on both hops, we characterized the secrecy rate guaranteed under uncertain Eve laws and cross-hop dependence, and approximated it at finite length. Any marginal class enters only through worst-case thresholds and any dependence knowledge only through a copula lower bound, so the design reduces to a scalar split of the outage budget, and the value of dependence knowledge is bounded by a comonotone gain computable from the marginals. In the synthetic scenario, the guarantee is nearly tight against a worst-in-library adversary and holds in every state, whereas data-driven designs matched in average outage offer more rate by violating the constraint for in-class laws and states. The cost decomposition depends on the setting: without access control, statistical ignorance of Eve and library coverage dominate; in a protected zone, robustness is cheap at $\epsilon=0.05$ while the model radius dominates at $0.02$; dependence is the smallest term throughout, also for a physically coupled eavesdropper. Kolmogorov sets are cheap for a declared error shape; Wasserstein sets certify every error with a given mean at a cost growing as $u^{-1/p}$.

The results are synthetic and conditional on declared threat laws, state knowledge, and a trusted relay domain; an eavesdropper whose position depends on the user's is outside the class, and the finite-length results rest on a normal approximation that is optimistic at a few hundred channel uses per hop. Measured threat libraries, state-conditioned optical laws, rigorous finite-length design, average-energy constraints, and multi-LED transmission are natural next steps.

\appendices
\section{Proof of Theorem~\ref{thm:frechet}}\label{app:frechet}
A joint law $Q$ with marginal CDFs $F_\rP,F_{\rV,j}$ and copula $C\ge C_L$ satisfies, by Sklar's theorem, $Q(\Out^c)=C(F_\rP(x_\rP),F_{\rV,j}(x_\rV))\ge C_L(F_\rP(x_\rP),F_{\rV,j}(x_\rV))\ge C_L(1-u,1-v)$, because $C_L$ is nondecreasing in each argument and $F_h(x_h)\ge1-\bar u_h(x_h)$ by \eqref{eq:Q}. Hence $Q(\Out)\le1-C_L(1-u,1-v)=u+v-\Chat_L(u,v)$. Conversely, choose marginals $F_h^{(k)}$ in the classes with $1-F_h^{(k)}(x_h)\to\bar u_h(x_h)$ and the joint CDF $C_L(F_\rP^{(k)}(x),F_{\rV,j}^{(k)}(y))$, which is admissible; since copulas are continuous, its outage tends to $1-C_L(1-u,1-v)$. For $C_\theta$ and $u+v\le1$, $1-\theta(1-u)(1-v)-(1-\theta)(1-u-v)=u+v-\theta uv$. \hfill$\blacksquare$

\section{Proofs of Theorem~\ref{thm:frontier} and Corollary~\ref{cor:dep}}\label{app:frontier}
\emph{Converse.} Take a feasible point of (P1) and let $u=\bar u_\rP(x_\rP)$, $v=\bar u_{\rV,j}(x_\rV)$. Since $C_L\le M$, $\Chat_L(u,v)\le\min\{u,v\}$, so by Theorem~\ref{thm:frechet} $\max\{u,v\}\le u+v-\Chat_L(u,v)\le\epsilon$; hence $u\le\epsilon$ and $v\le v_L(u)$. By \eqref{eq:Q}, $x_\rP\ge Q_\rP(u)$ and $x_\rV\ge Q_{\rV,j}(v)$. Combining the PLC inequalities of \eqref{eq:rates}, $R/\tau\le\J(pg_\rP)-\J(px_\rP)-2\kappa\le\cP(u)$, and likewise $R/(1-\tau)\le\cV(v_L(u))$ because $\cV$ is nondecreasing. If either bound is zero, then $R\le0$; otherwise $\max_\tau\min\{\tau x,(1-\tau)y\}=\HH(x,y)$ at $\tau=y/(x+y)$, so $R\le\HH(\cP(u),\cV(v_L(u)))$.

\emph{Achievability.} At $u^\star$ and the maximizers, the thresholds $x_h^\star=Q_h$ have exceedances at most $u^\star$ and $v_L(u^\star)$ by right-continuity of $\bar u_h$, so the worst-case outage is at most $\epsilon$ by Theorem~\ref{thm:frechet} and monotonicity. With $d_h^\star$ and $\tau^\star$ as stated, the randomization inequalities hold with equality and $R/\tau^\star=c_\rP=\J(p^\star g_\rP)-d^\star_\rP-\kappa$; the VLC hop is identical.

\emph{Corollary~\ref{cor:dep}.} If $C_L\le C_L'$ pointwise then $\Chat_L\le\Chat_L'$, so $v_L\le v_{L'}$, and \eqref{eq:frontier} is nondecreasing in $v$. Every copula satisfies $W\le C_L\le M$. For $M$, $u+v-\min\{u,v\}=\max\{u,v\}$, so $v_M(u)=\epsilon$ and the maximum of $\HH(\cP(u),\cV(\epsilon))$ is at $u=\epsilon$. \hfill$\blacksquare$

\section{Proof of Proposition~\ref{prop:w1}}\label{app:w1}
(i) Let $r>0$, $Q\in\mathcal B_r^p(P)$ and $\pi$ an optimal coupling of $L\sim P$ and $L'\sim Q$. Then $Q(L'>t)\le P(L>t)+a$ with $a=\pi(L\le t<L')$, and on that event $|L'-L|^p>(t-L)^p$. Among events $A$ of $\pi$-mass $a$ inside $\{L\le t\}$, $\E[(t-L)^p\ind_A]$ is smallest when $A$ carries the largest values of $L$, so $r^p\ge G(a)=\int_{F(t)-a}^{F(t)}(t-F_L^{-1}(w))^p\,dw$. Conversely, moving that portion to $t+\eta$ costs $G(a)+O(\eta)$, so $\sup_QQ(L>t)=1-F(t)+\sup\{a:G(a)\le r^p\}$. If $1-F(t)>u$ the supremum exceeds $u$ and $\varphi_u^p(t)=0<r^p$. Otherwise, let $b=F(t)-(1-u)\ge0$; then $G(b)=\varphi_u^p(t)$, and the supremum is at most $u$ iff $G(b)\ge r^p$, because $G$ is continuous and, at the threshold, strictly increasing beyond $b$ ($F_L^{-1}(w)<t$ for $w<1-u$ when $\varphi_u^p(t)=r^p>0$). As $\varphi_u^p$ is continuous and nondecreasing, $t_r(u)$ is well defined.

(ii) For $w\ge1-u$, $F_L^{-1}(w)\ge F_L^{-1}(1-u)$, so $\varphi_u^p(t)\le u([t-F_L^{-1}(1-u)]^+)^p$ and $\varphi_u^p(t_r)=r^p$ gives the lower bound. For $p=1$, also $\varphi_u^1(t)\ge\int_{1-u}^1(t-F_L^{-1}(w))\,dw=u[t-\mathrm{CVaR}_u(L)]$, which reaches $r$ at $t=\mathrm{CVaR}_u(L)+r/u$.

(iii) Couple $L=F_L^{-1}(U)$ and $\hat L^+=\widehat F_L^{-1}(U+\alpha)$ with $U$ uniform. Since $F_L\ge\widehat F_L-\alpha$, $L\le\hat L^+$ on $\{U\le1-\alpha\}$. For $Q\in\mathcal B_r^p(P)$ with coupling $(L,L')$, the variable $L'-L+\hat L^+$ on $\{U\le1-\alpha\}$, completed by $\widehat F_L^{-1}(U')$ on the remaining mass, has a law in $\mathcal B_r^p(\widehat P)$ and dominates $L'$ there. Hence $\sup_{\mathcal B_r^p(P)}Q(L>t)\le\alpha+\sup_{\mathcal B_r^p(\widehat P)}Q(L>t)$. \hfill$\blacksquare$

\section{Proofs for Section~\ref{sec:fbl}}\label{app:fbl}
\emph{Lemma~\ref{lem:tv}.} Let $\tilde Z_\rV$ be Eve's second-hop observation when the relay forwards $W$ with the same randomness and noise. By the assumptions $P_{WZ_\rP\tilde Z_\rV}=P_WP_{Z_\rP|W}P_{\tilde Z_\rV|W}$. With $\Psi=P_W\otimes P_{Z_\rP}\otimes P_{\tilde Z_\rV}$, the triangle inequality through $P_WP_{Z_\rP}P_{\tilde Z_\rV|W}$ gives $d_{\rm TV}(P_{WZ_\rP\tilde Z_\rV},\Psi)\le\delta_\rP+\delta_\rV$, because a common Markov kernel does not change total variation. For any $\Psi=P_W\otimes\Psi_Z$, $d_{\rm TV}(P_{WZ},P_WP_Z)\le d_{\rm TV}(P_{WZ},\Psi)+d_{\rm TV}(\Psi_Z,P_Z)\le2d_{\rm TV}(P_{WZ},\Psi)$. Finally, the actual and ideal observations coincide unless the relay errs, which changes each of the two distributions by at most $\epsilon_\rP$. The error bound is a union bound.

\emph{Theorem~\ref{thm:fbl}.} Within the normal approximation, a hop of length $m$ supports $R_h$ iff $R_h\le\J(\gamma_b)-\J(\gamma_e)-B/\sqrt m$ for some admissible power, so the converse and achievability of Appendix~\ref{app:frontier} carry over with $\cP(u)$, $\cV(v)$ replaced by $\cP(u;\tau n)$, $\cV(v;(1-\tau)n)$ and the end-to-end guarantees of Lemma~\ref{lem:tv}. For fixed power, $\tau[A-B/\sqrt{\tau n}]=\tau A-B\sqrt{\tau/n}$ has derivative $A-B/(2\sqrt{\tau n})>0$ wherever the bracket is positive; a maximum of nondecreasing functions is nondecreasing, and symmetrically for the VLC hop.

\emph{Corollary~\ref{cor:second}.} The crossing solves $f(\tau)=\tau A_\rP-B_\rP\sqrt{\tau/n}-(1-\tau)A_\rV+B_\rV\sqrt{(1-\tau)/n}=0$. With $\tau=\tau_\infty+\Delta\tau$, $f'(\tau_\infty)=A_\rP+A_\rV+O(n^{-1/2})$, so $\Delta\tau=[B_\rP\sqrt{\tau_\infty}-B_\rV\sqrt{1-\tau_\infty}]/[(A_\rP+A_\rV)\sqrt n]+O(1/n)$. Then $R_n=\tau A_\rP-B_\rP\sqrt{\tau/n}=\HH(A_\rP,A_\rV)+A_\rP\Delta\tau-B_\rP\sqrt{\tau_\infty/n}+O(1/n)$, and $A_\rP/(A_\rP+A_\rV)=1-\tau_\infty$ gives \eqref{eq:second}. \hfill$\blacksquare$

\section{Proof of Proposition~\ref{prop:lattice}}\label{app:cor}
(i) With $u_k=1+\eta_\rP-k/n_\rP$, the index $\lceil n_\rP(1-u+\eta_\rP)\rceil$ equals $k$ on $[u_k,u_{k-1})$, so $\cP$ is constant there, while $u\mapsto\cV(v_L(u))$ is nonincreasing; each interval's maximum is at its left endpoint, which is in $\Lambda$. A support bound only caps $Q_\rP$; for tabulated classes, the same holds with the grid. (ii) Monotonicity of $\cP$, $\cV\circ v_L$ and $\HH$. (iii) Each subdivision evaluates a new point of the finite set $\Lambda$; intervals without interior points contain no other candidate by (i), and every other discarded interval is within $\zeta$ of the incumbent by (ii). \hfill$\blacksquare$

\bibliographystyle{IEEEtran}
\bibliography{references}

\begin{thebibliography}{10}
\providecommand{\url}[1]{#1}
\csname url@samestyle\endcsname
\providecommand{\newblock}{\relax}
\providecommand{\bibinfo}[2]{#2}
\providecommand{\BIBentrySTDinterwordspacing}{\spaceskip=0pt\relax}
\providecommand{\BIBentryALTinterwordstretchfactor}{4}
\providecommand{\BIBentryALTinterwordspacing}{\spaceskip=\fontdimen2\font plus
\BIBentryALTinterwordstretchfactor\fontdimen3\font minus
  \fontdimen4\font\relax}
\providecommand{\BIBforeignlanguage}[2]{{%
\expandafter\ifx\csname l@#1\endcsname\relax
\typeout{** WARNING: IEEEtran.bst: No hyphenation pattern has been}%
\typeout{** loaded for the language `#1'. Using the pattern for}%
\typeout{** the default language instead.}%
\else
\language=\csname l@#1\endcsname
\fi
#2}}
\providecommand{\BIBdecl}{\relax}
\BIBdecl

\bibitem{komine2003}
T.~Komine and M.~Nakagawa, ``{Integrated system of white LED visible-light
  communication and power-line communication},'' \emph{IEEE Transactions on
  Consumer Electronics}, vol.~49, no.~1, pp. 71--79, 2003.

\bibitem{ma2013}
H.~Ma, L.~Lampe, and S.~Hranilovic, ``{Integration of indoor visible light and
  power line communication systems},'' in \emph{Proc. IEEE Int. Symp. Power
  Line Commun. Appl. (ISPLC)}, 2013, pp. 291--296.

\bibitem{ma2017jocn}
------, ``{Hybrid visible light and power line communication for indoor
  multiuser downlink},'' \emph{Journal of Optical Communications and
  Networking}, vol.~9, no.~8, pp. 635--647, 2017.

\bibitem{nlom2018}
S.~M. Nlom, A.~R. Ndjiongue, and K.~Ouahada, ``{Cascaded PLC--VLC channel: An
  indoor measurements campaign},'' \emph{IEEE Access}, vol.~6, pp.
  25\,230--25\,239, 2018.

\bibitem{jani2020}
M.~Jani, P.~Garg, and A.~Gupta, ``{Performance analysis of a mixed cooperative
  PLC--VLC system for indoor communication systems},'' \emph{IEEE Systems
  Journal}, vol.~14, no.~1, pp. 469--476, 2020.

\bibitem{jani2021tbc}
------, ``{On the performance of a cooperative PLC-VLC indoor broadcasting
  system consisting of mobile user nodes for IoT networks},'' \emph{IEEE
  Transactions on Broadcasting}, vol.~67, no.~1, pp. 289--298, 2021.

\bibitem{silva2025}
H.~S. Silva, H.~T.~P. Silva, P.~V.~B. Tom\'e, F.~A.~P. Figueiredo, E.~P.
  da~Silva, and R.~A.~A. de~Souza, ``{Cascaded multiwire-PLC/multiple-VLC
  system: Characterization and performance},'' arXiv:2506.06357, 2025.

\bibitem{raghava2010}
G.~D. Raghava and B.~S. Rajan, ``{Secrecy capacity of the Gaussian wire-tap
  channel with finite complex constellation input},'' arXiv:1010.1163, 2010.

\bibitem{aghdam2019}
S.~R. Aghdam, A.~Nooraiepour, and T.~M. Duman, ``{An overview of physical layer
  security with finite-alphabet signaling},'' \emph{IEEE Communications Surveys
  \& Tutorials}, vol.~21, no.~2, pp. 1829--1850, 2019.

\bibitem{wyner1975}
A.~D. Wyner, ``{The wire-tap channel},'' \emph{Bell System Technical Journal},
  vol.~54, no.~8, pp. 1355--1387, 1975.

\bibitem{bloch2008}
M.~Bloch, J.~Barros, M.~R.~D. Rodrigues, and S.~W. McLaughlin, ``{Wireless
  information-theoretic security},'' \emph{IEEE Transactions on Information
  Theory}, vol.~54, no.~6, pp. 2515--2534, 2008.

\bibitem{pittolo2014}
A.~Pittolo and A.~M. Tonello, ``{Physical layer security in power line
  communication networks: An emerging scenario, other than wireless},''
  \emph{IET Communications}, vol.~8, no.~8, pp. 1239--1247, 2014.

\bibitem{camponogara2021sj}
A.~Camponogara, H.~V. Poor, and M.~V. Ribeiro, ``{Physical layer security of
  in-home PLC systems: Analysis based on a measurement campaign},'' \emph{IEEE
  Systems Journal}, vol.~15, no.~1, pp. 617--628, 2021.

\bibitem{salem2017}
A.~Salem, K.~A. Hamdi, and E.~Alsusa, ``{Physical layer security over
  correlated log-normal cooperative power line communication channels},''
  \emph{IEEE Access}, vol.~5, pp. 13\,909--13\,921, 2017.

\bibitem{ahiadormey2021}
R.~K. Ahiadormey, P.~Anokye, H.-S. Jo, C.~Song, and K.-J. Lee, ``{Secrecy
  outage analysis in NOMA power line communications},'' \emph{IEEE
  Communications Letters}, vol.~25, no.~5, pp. 1448--1452, 2021.

\bibitem{korki2016tcom}
M.~Korki, J.~Zhang, C.~Zhang, and H.~Zayyani, ``{Block-sparse impulsive noise
  reduction in OFDM systems---A novel iterative Bayesian approach},''
  \emph{IEEE Transactions on Communications}, vol.~64, no.~1, pp. 271--284,
  2016.

\bibitem{korki2016tsp}
------, ``{Iterative Bayesian reconstruction of non-IID block-sparse
  signals},'' \emph{IEEE Transactions on Signal Processing}, vol.~64, no.~13,
  pp. 3297--3307, 2016.

\bibitem{camponogara2020sj}
A.~Camponogara, H.~V. Poor, and M.~V. Ribeiro, ``{PLC systems under the
  presence of a malicious wireless communication device: Physical layer
  security analyses},'' \emph{IEEE Systems Journal}, vol.~14, no.~4, pp.
  4901--4910, 2020.

\bibitem{camponogara2022}
A.~Camponogara, R.~D. Souza, and M.~V. Ribeiro, ``{The effective secrecy
  throughput of a broadband power line communication system under the presence
  of colluding wireless eavesdroppers},'' \emph{IEEE Access}, vol.~10, pp.
  85\,019--85\,029, 2022.

\bibitem{mohan2023}
V.~Mohan, A.~Mathur, and G.~Kaddoum, ``{Analyzing physical-layer security of
  PLC systems using DCSK: A copula-based approach},'' \emph{IEEE Open Journal
  of the Communications Society}, vol.~4, pp. 104--117, 2023.

\bibitem{kong2025}
Z.~Kong, L.~Gan, J.~Song, T.~Huang, W.~Yin, S.~Yan, and J.~Yuan, ``{Robust
  outage-constrained secrecy rate of hybrid power line and wireless
  communication with artificial noise-aided beamforming for smart grid},''
  \emph{IEEE Transactions on Communications}, vol.~73, no.~6, pp. 3940--3955,
  2025.

\bibitem{wang2018tcom}
J.-Y. Wang, C.~Liu, J.-B. Wang, Y.~Wu, M.~Lin, and J.~Cheng, ``{Physical-layer
  security for indoor visible light communications: Secrecy capacity
  analysis},'' \emph{IEEE Transactions on Communications}, vol.~66, no.~12, pp.
  6423--6436, 2018.

\bibitem{arfaoui2018}
M.~A. Arfaoui, A.~Ghrayeb, and C.~Assi, ``{Secrecy rate closed-form expressions
  for the SISO VLC wiretap channel with discrete input signaling},'' \emph{IEEE
  Communications Letters}, vol.~22, no.~7, pp. 1382--1385, 2018.

\bibitem{mostafa2015}
A.~Mostafa and L.~Lampe, ``{Physical-layer security for MISO visible light
  communication channels},'' \emph{IEEE Journal on Selected Areas in
  Communications}, vol.~33, no.~9, pp. 1806--1818, 2015.

\bibitem{mostafa2016}
------, ``{Optimal and robust beamforming for secure transmission in MISO
  visible-light communication links},'' \emph{IEEE Transactions on Signal
  Processing}, vol.~64, no.~24, pp. 6501--6516, 2016.

\bibitem{yin2018}
L.~Yin and H.~Haas, ``{Physical-layer security in multiuser visible light
  communication networks},'' \emph{IEEE Journal on Selected Areas in
  Communications}, vol.~36, no.~1, pp. 162--174, 2018.

\bibitem{cho2018}
S.~Cho, G.~Chen, and J.~P. Coon, ``{Physical layer security in visible light
  communication systems with randomly located colluding eavesdroppers},''
  \emph{IEEE Wireless Communications Letters}, vol.~7, no.~5, pp. 768--771,
  2018.

\bibitem{cho2018twc}
------, ``{Securing visible light communication systems by beamforming in the
  presence of randomly distributed eavesdroppers},'' \emph{IEEE Transactions on
  Wireless Communications}, vol.~17, no.~5, pp. 2918--2931, 2018.

\bibitem{itodo2026}
A.~E. Itodo and T.~G. Swart, ``{Stochastic geometry approach to secrecy
  analysis in visible light communication in the presence of randomly located
  eavesdroppers},'' \emph{Telecommunication Systems}, vol.~89, no.~1, 2026,
  art. no. 46, doi: 10.1007/s11235-025-01399-4.

\bibitem{abumarshoud2021}
H.~Abumarshoud, M.~D. Soltani, M.~Safari, and H.~Haas, ``{Realistic secrecy
  performance analysis for LiFi systems},'' \emph{IEEE Access}, vol.~9, pp.
  120\,675--120\,688, 2021.

\bibitem{arfaoui2020}
M.~A. Arfaoui, M.~D. Soltani, I.~Tavakkolnia, A.~Ghrayeb, M.~Safari, C.~M.
  Assi, and H.~Haas, ``{Physical layer security for visible light communication
  systems: A survey},'' \emph{IEEE Communications Surveys and Tutorials},
  vol.~22, no.~3, pp. 1887--1908, 2020.

\bibitem{zhao2023}
Y.~Zhao and X.~Zhao, ``{On the physical layer security of hybrid PLC/VLC
  network},'' in \emph{Proc. 3rd Int. Conf. Intelligent Communications and
  Computing (ICICC)}, Nanchang, China, 2023, pp. 56--59.

\bibitem{zhao2024}
X.~Zhao, Y.~Zhao, J.~Huang, W.~Zhao, and J.~Sun, ``{Physical-layer security for
  indoor hybrid PLC/VLC networks with NOMA},'' \emph{IEEE Open Journal of the
  Communications Society}, vol.~5, pp. 872--884, 2024.

\bibitem{zheng2015}
T.-X. Zheng, H.-M. Wang, F.~Liu, and M.~H. Lee, ``{Outage constrained secrecy
  throughput maximization for DF relay networks},'' \emph{IEEE Transactions on
  Communications}, vol.~63, no.~5, pp. 1741--1755, 2015.

\bibitem{liu2016}
C.~Liu, N.~Yang, R.~Malaney, and J.~Yuan, ``{Artificial-noise-aided
  transmission in multi-antenna relay wiretap channels with spatially random
  eavesdroppers},'' \emph{IEEE Transactions on Wireless Communications},
  vol.~15, no.~11, pp. 7444--7456, 2016.

\bibitem{senigagliesi2019}
L.~Senigagliesi, M.~Baldi, and S.~Tomasin, ``{Resource allocation for secure
  Gaussian parallel relay channels with finite-length coding and discrete
  constellations},'' \emph{EURASIP Journal on Wireless Communications and
  Networking}, vol. 2019, p. 276, 2019.

\bibitem{zhou2011}
X.~Zhou, M.~R. McKay, B.~Maham, and A.~Hjorungnes, ``{Rethinking the secrecy
  outage formulation: A secure transmission design perspective},'' \emph{IEEE
  Communications Letters}, vol.~15, no.~3, pp. 302--304, 2011.

\bibitem{ma2014}
S.~Ma, M.~Hong, E.~Song, X.~Wang, and D.~Sun, ``{Outage constrained robust
  secure transmission for MISO wiretap channels},'' \emph{IEEE Transactions on
  Wireless Communications}, vol.~13, no.~10, pp. 5558--5570, 2014.

\bibitem{liu2019}
X.~Liu, Y.~Gao, L.~Wang, N.~Sha, and S.~Wang, ``{Distributionally robust
  optimization for secure transmission with assisting jammer in MISO downlink
  networks},'' \emph{IEEE Communications Letters}, vol.~23, no.~2, pp.
  338--341, 2019.

\bibitem{wang2026}
Z.~Wang, X.~Tang, N.~Liu, J.~Liu, Q.~Du, L.~Chen, and T.~Lin,
  ``{Distributionally robust physical-layer security for satellite
  communication via aerial reconfigurable intelligent surface},''
  arXiv:2605.31526, 2026.

\bibitem{xie2021}
W.~Xie, ``{On distributionally robust chance constrained programs with
  Wasserstein distance},'' \emph{Mathematical Programming}, vol. 186, pp.
  115--155, 2021.

\bibitem{chen2023orl}
Z.~Chen, D.~Kuhn, and W.~Wiesemann, ``{On approximations of data-driven chance
  constrained programs over Wasserstein balls},'' \emph{Operations Research
  Letters}, vol.~51, no.~3, pp. 226--233, 2023.

\bibitem{campi2008}
M.~C. Campi and S.~Garatti, ``{The exact feasibility of randomized solutions of
  uncertain convex programs},'' \emph{SIAM Journal on Optimization}, vol.~19,
  no.~3, pp. 1211--1230, 2008.

\bibitem{besser2021tcom}
K.-L. Besser and E.~A. Jorswieck, ``{Bounds on the secrecy outage probability
  for dependent fading channels},'' \emph{IEEE Transactions on Communications},
  vol.~69, no.~1, pp. 443--456, 2021.

\bibitem{besser2021}
------, ``{Copula-based bounds for multi-user communications---Part II: Outage
  performance},'' \emph{IEEE Communications Letters}, vol.~25, no.~1, pp.
  8--12, 2021.

\bibitem{ghadi2021}
F.~{Rostami Ghadi} and G.~{Abed Hodtani}, ``{Copula-based analysis of physical
  layer security performances over correlated Rayleigh fading channels},''
  \emph{IEEE Transactions on Information Forensics and Security}, vol.~16, pp.
  431--440, 2021.

\bibitem{tankov2011}
P.~Tankov, ``{Improved Fr\'echet bounds and model-free pricing of multi-asset
  options},'' \emph{Journal of Applied Probability}, vol.~48, no.~2, pp.
  389--403, 2011.

\bibitem{lux2017}
T.~Lux and A.~Papapantoleon, ``{Improved Fr\'echet--Hoeffding bounds on
  $d$-copulas and applications in model-free finance},'' \emph{The Annals of
  Applied Probability}, vol.~27, no.~6, pp. 3633--3671, 2017.

\bibitem{embrechts2013}
P.~Embrechts, G.~Puccetti, and L.~R\"uschendorf, ``{Model uncertainty and VaR
  aggregation},'' \emph{Journal of Banking \& Finance}, vol.~37, no.~8, pp.
  2750--2764, 2013.

\bibitem{bartl2022}
D.~Bartl, M.~Kupper, T.~Lux, and A.~Papapantoleon, ``{Marginal and dependence
  uncertainty: Bounds, optimal transport, and sharpness},'' \emph{SIAM Journal
  on Control and Optimization}, vol.~60, no.~1, pp. 410--434, 2022.

\bibitem{tan2012}
V.~Y.~F. Tan, ``{Achievable second-order coding rates for the wiretap
  channel},'' in \emph{Proc. IEEE International Conference on Communication
  Systems (ICCS)}, Singapore, 2012, pp. 65--69.

\bibitem{yang2019}
W.~Yang, R.~F. Schaefer, and H.~V. Poor, ``{Wiretap channels: Nonasymptotic
  fundamental limits},'' \emph{IEEE Transactions on Information Theory},
  vol.~65, no.~7, pp. 4069--4093, 2019.

\bibitem{polyanskiy2010}
Y.~Polyanskiy, H.~V. Poor, and S.~Verd\'u, ``{Channel coding rate in the finite
  blocklength regime},'' \emph{IEEE Transactions on Information Theory},
  vol.~56, no.~5, pp. 2307--2359, 2010.

\bibitem{cuff2013}
P.~Cuff, ``{Distributed channel synthesis},'' \emph{IEEE Transactions on
  Information Theory}, vol.~59, no.~11, pp. 7071--7096, 2013.

\bibitem{mamaghani2024}
M.~{Tatar Mamaghani}, X.~Zhou, N.~Yang, A.~L. Swindlehurst, and H.~V. Poor,
  ``{Performance analysis of finite blocklength transmissions over wiretap
  fading channels: An average information leakage perspective},'' \emph{IEEE
  Transactions on Wireless Communications}, vol.~23, no.~10, pp.
  13\,252--13\,266, 2024.

\bibitem{williamson1990}
R.~C. Williamson and T.~Downs, ``{Probabilistic arithmetic. I. Numerical
  methods for calculating convolutions and dependency bounds},''
  \emph{International Journal of Approximate Reasoning}, vol.~4, no.~2, pp.
  89--158, 1990.

\bibitem{komine2004}
T.~Komine and M.~Nakagawa, ``{Fundamental analysis for visible-light
  communication system using LED lights},'' \emph{IEEE Transactions on Consumer
  Electronics}, vol.~50, no.~1, pp. 100--107, 2004.

\bibitem{galli2011}
S.~Galli, ``{A novel approach to the statistical modeling of wireline
  channels},'' \emph{IEEE Transactions on Communications}, vol.~59, no.~5, pp.
  1332--1345, 2011.

\bibitem{tonello2014}
A.~M. Tonello, F.~Versolatto, and A.~Pittolo, ``{In-home power line
  communication channel: Statistical characterization},'' \emph{IEEE
  Transactions on Communications}, vol.~62, no.~6, pp. 2096--2106, 2014.

\bibitem{yaacoub2022}
Y.~Yaacoub, F.~Nouvel, S.~Haese, and J.-Y. Baudais, ``{Can commercial LED bulbs
  pose a threat to PLC system security?}'' in \emph{Proc. IEEE Global
  Communications Conference (GLOBECOM)}, Rio de Janeiro, Brazil, 2022, pp.
  443--449.

\bibitem{liang2009}
Y.~Liang, G.~Kramer, H.~V. Poor, and S.~{Shamai (Shitz)}, ``{Compound wiretap
  channels},'' \emph{EURASIP Journal on Wireless Communications and
  Networking}, vol. 2009, 2009, art. no. 142374.

\bibitem{bloch2013}
M.~R. Bloch and J.~N. Laneman, ``{Strong secrecy from channel resolvability},''
  \emph{IEEE Transactions on Information Theory}, vol.~59, no.~12, pp.
  8077--8098, 2013.

\bibitem{nelsen2006}
R.~B. Nelsen, \emph{An Introduction to Copulas}, 2nd~ed.\hskip 1em plus 0.5em
  minus 0.4em\relax New York, NY, USA: Springer, 2006.

\bibitem{massart1990}
P.~Massart, ``{The tight constant in the Dvoretzky--Kiefer--Wolfowitz
  inequality},'' \emph{The Annals of Probability}, vol.~18, no.~3, pp.
  1269--1283, 1990.

\end{thebibliography}

\clearpage
\onecolumn
\setcounter{table}{0}\setcounter{figure}{0}
\renewcommand{\thetable}{S-\Roman{table}}\renewcommand{\thefigure}{S-\arabic{figure}}
\begin{center}
{\Large Supplementary Material for\\[2pt]``Robust Secrecy Frontiers for Cascaded Multiwire-PLC/Multi-LED VLC Links Under Marginal, Dependence, and Finite-Blocklength Uncertainty''}\\[8pt]
Mehdi Korki, Felipe A. P. de Figueiredo, Hadi Zayyani, and Rausley A. A. de Souza
\end{center}
\vspace{4pt}

\noindent This supplement records the simulation protocol, secondary results and numerical checks of the main paper. All tables and figures are generated from saved simulation results; the main symbols are listed in Table~S-I, and equation, theorem and section numbers refer to it.

\begin{table}[H]
\caption{Main notation of the paper}
\label{tab:notation}
\centering\footnotesize
\begin{tabular}{@{}p{.24\textwidth}p{.70\textwidth}@{}}\toprule
$M,K,N,J_E$ & PLC sites, branches per site, LEDs, optical Eves\\
$S;\ g_\rP,g_{\rV,j}$ & legitimate state; Bob's normalized coefficients\\
$E_\rP,\,E_{\rV,j}$ & Eve coalition coefficients\\
$p,a,j,\tau$ & PLC power, optical amplitude, LED, PLC time share\\
$R,\,d_h,\,x_h$ & confidential rate; randomization rate; Eve threshold\\
$\Out;\ \epsilon;\ u,v$ & secrecy outage; constraint; its PLC/VLC split\\
$\bar u_h,\,Q_h$ & worst-case exceedance and threshold of hop $h$\\
$\eta_h=\varrho_h+\alpha_h$ & Kolmogorov radius: model + sampling\\
$\Delta,\ r$ & gain margin (dB); Wasserstein radius (dB)\\
$C_L,\,\Chat_L,\,v_L$ & copula lower bound, its survival form, split rule\\
$\J,\ V;\ \HH$ & binary-input information and dispersion; $\HH(x,y)=\tfrac{xy}{x+y}$\\
$n,\ \epsilon_r,\ \delta$ & frame length; decoding error; leakage\\
$\kappa$ & asymptotic information margin\\
$\Rb,\,\Rb_q,\,P_{\rm out}$ & offered rate, secrecy throughput, outage frequency\\\bottomrule
\end{tabular}
\end{table}

\section*{S1\quad Scope}
Channel coefficients are constant within a frame. Eavesdroppers are passive and positioned before the action is chosen. The asymptotic results concern secrecy-outage events; the finite-length results use the normal approximation of the per-hop achievability bound and are not simulations of a constructed code. No leakage measurement or hardware experiment is included, and all channel and threat parameters are synthetic. The library laws are declared by the designer; the sampling-error control bounds Monte Carlo error on these laws and is not a guarantee learned from measurements of an eavesdropper.

\section*{S2\quad Deferred proofs}
\emph{Proposition~1 (per-hop coding).} Within a frame the noise states are constant, so every receiver sees conditionally Gaussian noise. A coalition observing $\mathbf Y=\sqrt w\,\mathbf hX+\mathbf N$, $\mathbf N\sim\mathcal N(\mathbf 0,\boldsymbol\Sigma)$, has the sufficient statistic $\mathbf h^T\boldsymbol\Sigma^{-1}\mathbf Y$ for $X$, a scalar binary-input Gaussian channel with SNR $w\mathbf h^T\boldsymbol\Sigma^{-1}\mathbf h=wE_h$. For $\gamma'\le\gamma$ the channel with SNR $\gamma'$ is obtained from that with SNR $\gamma$ by scaling and adding independent Gaussian noise, so by data processing $I(W;Z^n(\gamma'))\le I(W;Z^n(\gamma))$ for any code (and the same holds for total variation, which is used in Section~V). It therefore suffices to secure the threshold channel with SNR $w_hx_h$. For this wiretap channel with uniform binary inputs, resolvability-based codes \cite{bloch2013} of rate $R_h$ and randomization rate $d_h$ are reliable if $R_h+d_h<\J(w_hg_h)$ and strongly secure if $d_h>\J(w_hx_h)$; the admissibility conditions imply both with $R_\rP=R/\tau$, $R_\rV=R/(1-\tau)$.

\emph{Lemma~2 (two-hop leakage).} Let $\tilde Z_\rV$ be Eve's second-hop observation when the relay re-encodes the true $W$ with the same private randomness and noise, and $B=\ind\{\hat W\ne W\}$. By the assumptions, $Z_\rP-W-\tilde Z_\rV$ is a Markov chain, so $I(W;Z_\rP,\tilde Z_\rV)\le I(W;Z_\rP)+I(W;\tilde Z_\rV)$. Further, $I(W;Z_\rP,Z_\rV)\le I(W;Z_\rP,\tilde Z_\rV)+I(W;B\mid Z_\rP,\tilde Z_\rV)+I(W;Z_\rV\mid Z_\rP,\tilde Z_\rV,B)$. The second term is at most $h_2(p_n)$; in the third, $Z_\rV=\tilde Z_\rV$ when $B=0$, so it is at most $p_nnR$.

\emph{Corollary~2.} (i) A positive rate needs $u\ge w_\rP^\circ$ and $v\ge w_\rV^\circ$, and the worst-case outage is nondecreasing in both. (ii) For every $a,v$, $\J(a^2g_{\rV,j})\ge\J(a^2g_{\rV,k})$ and $\J(a^2Q_{\rV,j}(v))\le\J(a^2Q_{\rV,k}(v))$, so the frontier of LED $j$ dominates.

\emph{Proposition~5 (selection-safe envelopes).} For $n$ independent samples, $\Pr(\sup_x|\widehat F-F|>\alpha)\le2e^{-2n\alpha^2}$ \cite{massart1990}. Each of the two PLC and $n_LN$ optical empirical CDFs fails with probability at most $\delta_\rP/2$ and $\delta_\rV/(n_LN)$; take a union bound. Scaling a sample by a state-dependent constant does not change the uniform error. On the good event a law within Kolmogorov distance $\varrho_h$ of a library law satisfies $F\ge\min_\ell\widehat F_\ell-\alpha_h-\varrho_h$ uniformly, hence at any data-dependent threshold; for the Wasserstein class, Proposition~2(iii) applies law by law.

\section*{S3\quad Scale-family PLC law}
With $D_K=1-\rho_g-\rho_n+K\rho_n$, the legitimate log-gains $\Theta_{m,k}$ are jointly Gaussian with a common factor $\nu_0$, and the site covariance $(1-\rho_g-\rho_n)I+\rho_n\mathbf 1\mathbf 1^T$ has inverse row sums $1/D_K$. The posterior precision of $\nu_0$ is therefore $1+\rho_gMK/D_K$ and its mean is $\mu(S)=v_0\sqrt{\rho_g}D_K^{-1}\sum_{m,k}\Theta_{m,k}$. Writing $\nu_0=\mu(S)+\sqrt{v_0}\xi$,
\[
E_\rP=e^{s_E\sqrt{\rho_E}\mu(S)}\sum_{\ell=1}^2\frac{\beta_\ell\exp\!\big(-s_E^2/2+s_E(\sqrt{\rho_Ev_0}\,\xi+\sqrt{1-\rho_E}\,\nu_{E,\ell})\big)}{1+\Gamma(I_0+I_{E,\ell})}.
\]
The code draws $2^{20}$ samples of the sum for each $I_0\in\{0,1\}$ once (seed 44001), sorts them, and obtains every conditional quantile by one index lookup and one multiplication. A unit test compares the scaled base law with direct per-state posterior sampling. For the multiwire study the base law is regenerated for each $(M,K)$, since $v_0$ changes.

\section*{S4\quad Experiment protocol}
\textbf{Frames.} Test: \NFrames{} frames (seed 582731). Sensitivity: 4000 frames (seed 328921) with an independently drawn local-law mixture. Static-code calibration: 1200 frames (seed 810023). Multiwire: 4000 frames (seed 912335). Access-controlled scenario: 4000 frames (seed 660417). Optical libraries use $10^5$ coalition samples per law (seeds 14001--14005; access-controlled 51001--51003).

\textbf{Policies.} Every adaptive policy is first evaluated on a 129-point risk grid and then refined by the quantile-lattice branch and bound wherever the bracket exceeds $2\times10^{-4}$ bits per use; the largest remaining bracket over all policies is \MaxGap. EQ-RISK is exact at $u=\epsilon/2$. FIXED-CODE selects one of 162 static tuples on the calibration frames and uses minimum feasible powers. MEAN-GAP is a principle-level adaptation of expected-secrecy access-point selection, not a reproduction of another paper's system. CDI-PROD transplants the known-CDI, separate-codebook, independent-hop design principle of Zheng \emph{et al.} to this binary-input channel: it treats the first local law as exact and uses the product rule; it is not a reproduction of their Rayleigh-fading closed forms. GENIE maximizes the same frontier with Eve's realized coefficients.

\textbf{Out-of-class tests.} \emph{Reflections}: Eve positions are those of the local laws; first-order diffuse reflections from the four walls (reflectance 0.7, $16\times12$ panels per wall) are added to Eve's gains. \emph{Near Bob}: each Eve is uniform in a disc of radius 1\,m around Bob, clipped to the room. \emph{Outdated impulse state}: the controller's common and per-site impulse indicators are an independent redraw from their prior while the gains are current; reliability is checked against the true legitimate coefficient.

\textbf{Access-controlled scenario.} Eve's receivers are confined to $x\ge1$\,m. The support bound for LED $j$ is $J_E$ times the coefficient of a detector at the closest zone point that is aimed at the LED, which upper-bounds every position and orientation in the zone. The library has three zone laws: uniform; rectangle $[1,3]\times[-2,2]$\,m with probability 0.7; rectangle $[1.5,3]\times[-1,3]$\,m with probability 0.7.

\textbf{Slack decomposition and calibration.} For admitted RFR frames the true PLC exceedance probability at the chosen threshold is read from the base law and the optical one from the three library CDFs (their minimum for the envelope, their mean for the mixture). The dB equivalents of a Kolmogorov radius are the largest gain-scale factors whose scaled law stays within that distance of the first PLC base law and of the first optical law at LED~1.

\section*{S5\quad Finite-blocklength validation}
\begin{table}[H]\centering\footnotesize
\caption{Normal approximation versus a rigorous random-coding achievability bound (dependence-testing reliability bound, soft-covering leakage bound, Monte Carlo with $10^5$ draws) for per-hop SNR pairs at the quartiles of the secrecy gap of admitted RFR frames; $\epsilon_r=\delta=10^{-3}$, bits per use.}\label{tab:fblval}
\begin{tabular}{@{}lrrrrrrr@{}}\toprule Hop & Quant. & $\gamma_b$ & $\gamma_e$ & $m$ & $\infty$ & Normal & Rigorous\\\midrule
PLC & 0.25 & 2.64 & 0.84 & 256 & 0.377 & 0.097 & -0.058 \\
PLC & 0.25 & 2.64 & 0.84 & 512 & 0.377 & 0.179 & 0.092 \\
PLC & 0.25 & 2.64 & 0.84 & 1024 & 0.377 & 0.237 & 0.192 \\
PLC & 0.50 & 2.85 & 0.66 & 256 & 0.468 & 0.198 & 0.042 \\
PLC & 0.50 & 2.85 & 0.66 & 512 & 0.468 & 0.277 & 0.188 \\
PLC & 0.50 & 2.85 & 0.66 & 1024 & 0.468 & 0.333 & 0.287 \\
PLC & 0.75 & 3.27 & 0.59 & 256 & 0.536 & 0.279 & 0.122 \\
PLC & 0.75 & 3.27 & 0.59 & 512 & 0.536 & 0.354 & 0.265 \\
PLC & 0.75 & 3.27 & 0.59 & 1024 & 0.536 & 0.407 & 0.357 \\
VLC & 0.25 & 1.84 & 1.36 & 256 & 0.105 & -0.195 & -0.344 \\
VLC & 0.25 & 1.84 & 1.36 & 512 & 0.105 & -0.107 & -0.190 \\
VLC & 0.25 & 1.84 & 1.36 & 1024 & 0.105 & -0.045 & -0.093 \\
VLC & 0.50 & 2.01 & 1.18 & 256 & 0.184 & -0.113 & -0.259 \\
VLC & 0.50 & 2.01 & 1.18 & 512 & 0.184 & -0.026 & -0.112 \\
VLC & 0.50 & 2.01 & 1.18 & 1024 & 0.184 & 0.035 & -0.015 \\
VLC & 0.75 & 2.41 & 1.03 & 256 & 0.287 & -0.000 & -0.146 \\
VLC & 0.75 & 2.41 & 1.03 & 512 & 0.287 & 0.084 & -0.000 \\
VLC & 0.75 & 2.41 & 1.03 & 1024 & 0.287 & 0.143 & 0.093 \\
\bottomrule\end{tabular}\end{table}

\textbf{Rigorous bound.} For a hop of $m$ uses, message rate $R$ and randomization rate $d$, a random code with i.i.d.\ uniform inputs and $2^{m(R+d)}$ codewords has average error at most $\E[\exp(-[\imath-\log_2(2^{m(R+d)}-1)/2]^+\ln2)]$ by the dependence-testing bound \cite{polyanskiy2010}, and, by the soft-covering lemma \cite{cuff2013}, average total variation between Eve's output for a fixed message and the product output at most $\Pr[\imath_e>g]+\tfrac12\sqrt{2^{g}/2^{md}}$ for every $g$, where $\imath,\imath_e$ are the information densities of $m$ uses at Bob's and at Eve's threshold SNR. By Markov's inequality a code exists whose error is at most $3$ times and whose leakage is at most $6$ times the averages, with a further factor $2$ from the conditional to the joint total variation; the table reports $R=(\log_2M-\log_2L)/m$, where $\log_2L=md$ is the smallest randomization meeting the leakage bound (minimized over $g$) and $\log_2M$ the largest codebook meeting the error bound, both found by bisection with the expectations estimated from $10^5$ Monte Carlo draws (seed 630001). Up to this Monte Carlo error the bound is rigorous. The normal approximation omits the $O(\log m/m)$ term and these constants; it is optimistic by tens of percent at $m\le512$ and within about $15$--$20\%$ at $m=1024$ on the PLC hop.

\begin{figure}[H]\centering\includegraphics[width=.6\textwidth]{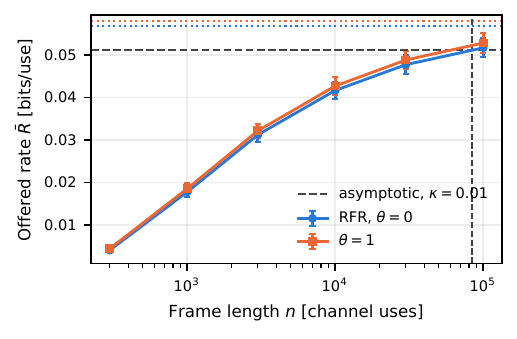}
\caption{Offered rate versus frame length (sensitivity frames, $\epsilon=0.20$, $\epsilon_r=\delta=10^{-3}$, $95\%$ intervals). Dotted: $n=\infty$ without margin; dashed: asymptotic design with $\kappa=0.01$ and the frame length at which the finite-length design matches it.}\label{fig:fblsupp}\end{figure}

\section*{S6\quad Additional robustness tests}
\begin{figure}[H]
\centering\includegraphics[width=.6\textwidth]{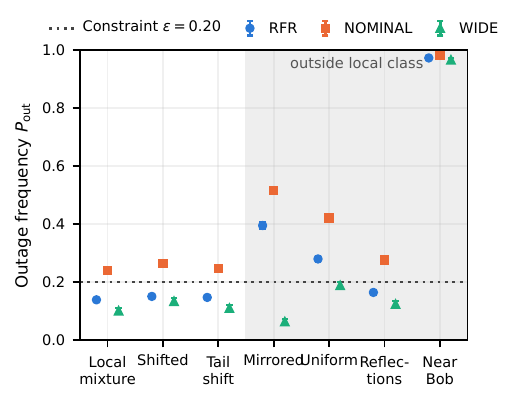}
\caption{Outage frequency on held-out threat laws ($95\%$ Wilson intervals). The tail shift moves mass $\varrho_h$ of each marginal to an extreme gain and is inside the local class. Shaded laws are outside it: mirrored hotspot, uniform room, local laws with first-order wall reflections, and both Eves within 1\,m of Bob.}
\label{fig:shift}
\end{figure}

\textbf{Adversary and per-state outage.} For each admitted test frame and design, the adversary picks the local library law $\ell^\star$ with the largest optical exceedance at the chosen LED and threshold, and draws $(E_\rP,E_{\rV,j})=(c(S)F_{0}^{-1}(U),F_{\ell^\star,j}^{-1}(1-U))$ with a common uniform $U$ from a fresh PLC base sample ($2^{20}$ draws, seed 44201) and fresh optical samples (seeds 16001--16003). The error families multiply both coefficients by $10^{e/10}$; the band error is applied to the quantile $U$ (resp.\ $1-U$) above $0.7$. The per-state outage under the mixture is $1-(1-p_\rP)(1-\bar p_\rV)$ with $\bar p_\rV$ the mean of the three optical exceedances, and under the worst library law $\min\{1,p_\rP+\max_\ell p_{\rV,\ell}\}$.

\textbf{Ladder calibration.} The radii are the largest distances between each library law and its perturbation by the declared Laplace error, from independent draws (Table~\ref{tab:families}); the W$_1$ and W$_2$ radii are the population values $B$ and $\sqrt2B$, and the gain margin is the $95\%$ quantile $B\ln20$ of $|e|$. The TV and KL thresholds use the class definitions of Section~III-B of the paper.
\begin{table}[H]\centering\footnotesize
\caption{Largest distance, over the PLC base laws and all optical library laws, between a library law and its perturbation by each error family (independent draws; KL in nats; Wasserstein and $\infty$-distance in dB). A set certifies a family if its radius is at least the corresponding entry.}\label{tab:families}
\begin{tabular}{@{}lrrrrrr@{}}\toprule Error & Kolmogorov & TV & KL & W$_1$ & W$_2$ & W$_\infty$\\\midrule
laplace & 0.0018 & 0.0406 & 0.0061 & 0.100 & 0.142 & 1.60 \\
bias & 0.0165 & 0.0451 & 0.0086 & 0.100 & 0.100 & 0.10 \\
band & 0.0528 & 0.0534 & 0.0618 & 0.100 & 0.183 & 0.33 \\
heavy & 0.0021 & 0.0395 & 0.0060 & 0.101 & 0.197 & 32.35 \\
\bottomrule\end{tabular}\end{table}

\textbf{Sequential decomposition.} For comparison with the Shapley attribution, the sequential decomposition (library, then radius, then dependence) is
\begin{table}[t]
\caption{Price-of-robustness decomposition (4\,000 sensitivity frames, $\epsilon=0.20$, $\kappa$ replaced by derived back-offs, $\epsilon_r=\delta=10^{-3}$). Offered rate $\Rb$ in $10^{-2}$ bits per use; in parentheses, \% of the row above. $P_{\rm out}$ at $n=\infty$ in \%. Largest search bracket $2.6\times10^{-4}$.}
\label{tab:decomp}
\centering\footnotesize\setlength{\tabcolsep}{2.5pt}
\begin{tabular}{@{}lrrrr@{}}\toprule
Knowledge / guarantee & $n=\infty$ & $n=10^4$ & $n=10^3$ & $P_{\rm out}$\\\midrule
GENIE (Eve known) & 24.29 & 22.13 & 17.85 & -- \\
Law known & 9.81 (40) & 7.95 (36) & 4.57 (26) & 19.2 \\
Library union & 6.28 (64) & 4.69 (59) & 2.14 (47) & 15.2 \\
$+\varrho_h$ ($\theta=1$) & 5.79 (92) & 4.27 (91) & 1.85 (87) & 14.2 \\
RFR ($\theta=0$) & 5.68 (98) & 4.17 (98) & 1.78 (96) & 14.0 \\
\bottomrule\end{tabular}
\end{table}

\textbf{Coupled eavesdropper.} Joint samples ($2^{18}$ per local law; held-out seeds 91001--91021) draw Eve~1's position from the local law and attenuate her wired-tap term by $10^{-a\,d/10}$, with $d$ the Manhattan distance to the distribution box; the radiated receiver and Eve~2 are unchanged. The library has two PLC base laws per local law; the PLC threshold is the largest of their Kolmogorov-envelope quantiles.
\begin{table}[H]\centering\footnotesize
\caption{Physically coupled eavesdropper (sensitivity frames, $\epsilon=0.2$): largest $|\tau|$ (Kendall) over LEDs, fitted Gaussian-copula correlation, and offered rate ($10^{-2}$ bits per use) / outage frequency (\%) of the designs with $\theta=0$, $\theta=1$ and the fitted copula.}\label{tab:coupled}
\begin{tabular}{@{}lrrrrr@{}}\toprule Distribution box, attenuation & $\max|\tau|$ & $\rho_c$ & $\theta=0$ & $\theta=1$ & Copula\\\midrule
box east, 0.75 dB/m & 0.091 & -0.122 & 5.25 / 12.8 & 5.37 / 13.1 & 5.32 / 12.9 \\
box west, 0.75 dB/m & 0.092 & -0.032 & 5.42 / 12.7 & 5.54 / 12.9 & 5.53 / 12.9 \\
box east, 2 dB/m & 0.160 & -0.201 & 5.43 / 13.0 & 5.55 / 13.2 & 5.48 / 13.1 \\
box west, 2 dB/m & 0.125 & -0.065 & 5.61 / 12.8 & 5.73 / 13.1 & 5.70 / 13.1 \\
\bottomrule\end{tabular}\end{table}

\section*{S7\quad Finite-blocklength and ambiguity details}
\textbf{Dispersion table.} $V(\gamma)$ is tabulated by $192$-point Gauss--Hermite quadrature on the same $24\,001$-point log-SNR grid as $\J$ and agrees with adaptive integration to better than $10^{-7}$. For binary inputs $V(10)\approx0.010$ bits$^2$, two orders of magnitude below the Gaussian-input value $\tfrac12\log^2e\,(1-(1+\gamma)^{-2})$; using the latter would grossly overstate the finite-length loss at high SNR.

\textbf{Finite-length solver.} For each state the solver evaluates a 65-point risk grid; at each grid point and LED it bisects the time share (18 steps) for the crossing of Theorem~3, and it bounds each risk cell with the PLC frontier at its right end and the VLC frontier at its left end. The four cells with the largest bounds are split eightfold for up to four rounds; the largest remaining bracket is reported with each result. States whose asymptotic bound is zero are skipped, since a finite-length rate cannot exceed it. With $n=\infty$ the solver reproduces the lattice solver within $2\times10^{-4}$ bits per use (unit test).

\begin{figure}[H]\centering\includegraphics[width=.6\textwidth]{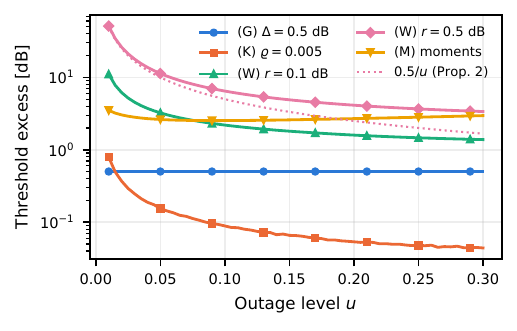}
\caption{Excess of the worst-case threshold over the nominal quantile (PLC base law without common impulse) versus the outage level $u$. The Wasserstein thresholds follow the $r/u$ law of Proposition~2(ii).}\end{figure}

\begin{table}[htbp]\centering\footnotesize
\caption{Copula families on the sensitivity frames. Rate of the copula-aware design, gain over $\theta=0$ (\%), observed outage (\%) of the copula-aware, $\theta=0$ and $\theta=1$ designs under held-out gains drawn with the copula (for $\theta=0$ the countermonotone copula, for $\theta=1$ independence), and the worst-case outage of the $\theta=1$ design over the envelope class with that copula.}\label{tab:copula}
\begin{tabular}{@{}rllrrrrrr@{}}\toprule $\epsilon$ & Family & Par. & $\bar R$ & Gain & $P^{C}_{\rm out}$ & $P^{0}_{\rm out}$ & $P^{1}_{\rm out}$ & Worst $\theta{=}1$\\\midrule
0.2 & theta & 0 & 0.05110 & 0.00 & 13.8 & 13.8 & 13.9 & 0.2099 \\
0.2 & theta & 1 & 0.05221 & 2.18 & 13.8 & 13.7 & 13.8 & 0.2000 \\
0.2 & gauss & -0.9 & 0.05110 & 0.00 & 13.5 & 13.5 & 13.7 & 0.2099 \\
0.2 & gauss & -0.6 & 0.05111 & 0.01 & 13.4 & 13.4 & 13.5 & 0.2097 \\
0.2 & gauss & -0.3 & 0.05134 & 0.46 & 13.4 & 13.4 & 13.5 & 0.2069 \\
0.2 & gauss & 0.3 & 0.05396 & 5.59 & 12.4 & 12.0 & 12.2 & 0.1980 \\
0.2 & gauss & 0.6 & 0.05665 & 10.85 & 14.4 & 13.3 & 13.7 & 0.1956 \\
0.2 & gauss & 0.9 & 0.06048 & 18.34 & 13.6 & 12.7 & 12.7 & 0.1945 \\
0.2 & fgm & -1 & 0.05131 & 0.41 & 14.1 & 14.1 & 14.2 & 0.2079 \\
0.2 & fgm & 1 & 0.05319 & 4.09 & 13.6 & 13.0 & 13.4 & 0.1989 \\
0.2 & comonotone & 0 & 0.06343 & 24.12 & 18.8 & 13.6 & 13.7 & 0.1945 \\
0.1 & theta & 0 & 0.01042 & 0.00 & 6.2 & 6.2 & 6.3 & 0.1020 \\
0.1 & theta & 1 & 0.01063 & 1.97 & 5.3 & 5.2 & 5.3 & 0.1000 \\
0.1 & gauss & -0.9 & 0.01042 & 0.00 & 6.6 & 6.6 & 6.6 & 0.1020 \\
0.1 & gauss & -0.6 & 0.01042 & 0.00 & 6.6 & 6.6 & 6.6 & 0.1020 \\
0.1 & gauss & -0.3 & 0.01045 & 0.26 & 6.2 & 6.1 & 6.4 & 0.1017 \\
0.1 & gauss & 0.3 & 0.01114 & 6.85 & 5.4 & 5.2 & 5.3 & 0.0985 \\
0.1 & gauss & 0.6 & 0.01208 & 15.90 & 7.5 & 6.9 & 7.2 & 0.0961 \\
0.1 & gauss & 0.9 & 0.01342 & 28.76 & 7.3 & 6.5 & 6.4 & 0.0939 \\
0.1 & fgm & -1 & 0.01044 & 0.19 & 5.7 & 5.8 & 5.7 & 0.1018 \\
0.1 & fgm & 1 & 0.01083 & 3.86 & 5.5 & 5.3 & 5.4 & 0.0994 \\
0.1 & comonotone & 0 & 0.01411 & 35.37 & 10.2 & 6.5 & 6.4 & 0.0938 \\
\bottomrule\end{tabular}\end{table}

\textbf{Copula experiments.} Held-out pairs are drawn as $E_\rP=e^{s_E\sqrt{\rho_E}\mu(S)}F_0^{-1}(U_1)$ and $E_{\rV,j}=F_{\ell,j}^{-1}(U_2)$ with $(U_1,U_2)$ from the stated copula (for the class $\theta=0$ its extreme member, the countermonotone copula $U_2=1-U_1$; for $\theta=1$ independence), a fresh base sample ($2^{18}$ draws, seed 44101) and fresh optical samples of the frame's local law ($10^5$ draws, seeds 15001--15003). The worst-case outage over the envelope class uses the exceedances of the chosen thresholds under the design envelope.

\section*{S8\quad Additional results}
\begin{table}[t]
\caption{Price of model uncertainty at $\epsilon=0.20$: common Kolmogorov radius $\varrho_\rP=\varrho_\rV$ (gain margin $0$\,dB) and gain margin on both Eve laws ($\varrho_h=0.005$). Offered rate in bits per use; admission and outage in \%.}
\label{tab:uncertainty}
\centering\footnotesize
\begin{tabular}{@{}lrrr@{}}\toprule
Setting & $\Rb$ & Adm. & $P_{\rm out}$\\\midrule
$\varrho_h=0$ & 0.0562 & 46 & 14.8 \\
$\varrho_h=0.005$ & 0.0511 & 43 & 14.1 \\
$\varrho_h=0.01$ & 0.0463 & 41 & 13.8 \\
$\varrho_h=0.025$ & 0.0325 & 34 & 11.9 \\
$\varrho_h=0.05$ & 0.0134 & 20 & 7.7 \\
\midrule
margin $0.5$ dB & 0.0416 & 38 & 12.8 \\
margin $1$ dB & 0.0331 & 33 & 11.4 \\
margin $2$ dB & 0.0192 & 23 & 10.0 \\
margin $3$ dB & 0.0102 & 15 & 7.2 \\
\bottomrule\end{tabular}
\end{table}

\begin{longtable}{@{}llrrrr@{}}
\caption{Held-out laws: admission, offered rate, secrecy throughput and outage frequency.}\label{tab:all}\\
\toprule Law & Policy & Admission & $\bar R$ & $\bar R_q$ & $P_{\rm out}$\\\midrule\endfirsthead
\toprule Law & Policy & Admission & $\bar R$ & $\bar R_q$ & $P_{\rm out}$\\\midrule\endhead
mixture & RFR & 0.4212 & 0.04999 & 0.04297 & 0.1385 \\
mixture & WIDE & 0.1941 & 0.01429 & 0.01285 & 0.1002 \\
mixture & PQD & 0.4244 & 0.05108 & 0.04378 & 0.1413 \\
mixture & NOMINAL & 0.6092 & 0.10960 & 0.08366 & 0.2391 \\
mixture & CDI-PROD & 0.6210 & 0.11583 & 0.08697 & 0.2509 \\
east & RFR & 0.4212 & 0.04999 & 0.04512 & 0.0967 \\
east & WIDE & 0.1941 & 0.01429 & 0.01339 & 0.0623 \\
east & PQD & 0.4244 & 0.05108 & 0.04595 & 0.0996 \\
east & NOMINAL & 0.6092 & 0.10960 & 0.08947 & 0.1863 \\
east & CDI-PROD & 0.6210 & 0.11583 & 0.09298 & 0.1993 \\
shifted & RFR & 0.4212 & 0.04999 & 0.04270 & 0.1503 \\
shifted & WIDE & 0.1941 & 0.01429 & 0.01240 & 0.1329 \\
shifted & PQD & 0.4244 & 0.05108 & 0.04355 & 0.1524 \\
shifted & NOMINAL & 0.6092 & 0.10960 & 0.08191 & 0.2635 \\
shifted & CDI-PROD & 0.6210 & 0.11583 & 0.08519 & 0.2752 \\
diffuse & RFR & 0.4212 & 0.04999 & 0.04181 & 0.1544 \\
diffuse & WIDE & 0.1941 & 0.01429 & 0.01282 & 0.1010 \\
diffuse & PQD & 0.4244 & 0.05108 & 0.04261 & 0.1568 \\
diffuse & NOMINAL & 0.6092 & 0.10960 & 0.08059 & 0.2596 \\
diffuse & CDI-PROD & 0.6210 & 0.11583 & 0.08359 & 0.2730 \\
contaminated & RFR & 0.4212 & 0.04999 & 0.04258 & 0.1468 \\
contaminated & WIDE & 0.1941 & 0.01429 & 0.01270 & 0.1095 \\
contaminated & PQD & 0.4244 & 0.05108 & 0.04337 & 0.1495 \\
contaminated & NOMINAL & 0.6092 & 0.10960 & 0.08282 & 0.2467 \\
contaminated & CDI-PROD & 0.6210 & 0.11583 & 0.08611 & 0.2585 \\
mirrored & RFR & 0.4212 & 0.04999 & 0.02665 & 0.3947 \\
mirrored & WIDE & 0.1941 & 0.01429 & 0.01340 & 0.0628 \\
mirrored & PQD & 0.4244 & 0.05108 & 0.02698 & 0.3975 \\
mirrored & NOMINAL & 0.6092 & 0.10960 & 0.04600 & 0.5151 \\
mirrored & CDI-PROD & 0.6210 & 0.11583 & 0.04716 & 0.5288 \\
uniform & RFR & 0.4212 & 0.04999 & 0.03509 & 0.2794 \\
uniform & WIDE & 0.1941 & 0.01429 & 0.01158 & 0.1877 \\
uniform & PQD & 0.4244 & 0.05108 & 0.03568 & 0.2828 \\
uniform & NOMINAL & 0.6092 & 0.10960 & 0.06182 & 0.4206 \\
uniform & CDI-PROD & 0.6210 & 0.11583 & 0.06318 & 0.4387 \\
reflect & RFR & 0.4212 & 0.04999 & 0.04172 & 0.1641 \\
reflect & WIDE & 0.1941 & 0.01429 & 0.01252 & 0.1234 \\
reflect & PQD & 0.4244 & 0.05108 & 0.04251 & 0.1666 \\
reflect & NOMINAL & 0.6092 & 0.10960 & 0.07976 & 0.2755 \\
reflect & CDI-PROD & 0.6210 & 0.11583 & 0.08267 & 0.2890 \\
nearbob & RFR & 0.4212 & 0.04999 & 0.00060 & 0.9725 \\
nearbob & WIDE & 0.1941 & 0.01429 & 0.00026 & 0.9655 \\
nearbob & PQD & 0.4244 & 0.05108 & 0.00062 & 0.9723 \\
nearbob & NOMINAL & 0.6092 & 0.10960 & 0.00076 & 0.9833 \\
nearbob & CDI-PROD & 0.6210 & 0.11583 & 0.00069 & 0.9848 \\
\bottomrule
\end{longtable}

\begin{table}[htbp]\centering\caption{Multiwire/site sensitivity (4000 frames). Normalization divides the legitimate branch gains by $K$.}\label{tab:multiwire}\begin{tabular}{rrrrrrr}\toprule $M$ & $K$ & $G/K$ & $\bar R$ & $\bar R_q$ & Admission & $P_{\rm out}$\\\midrule
2 & 1 & no & 0.03140 & 0.02701 & 0.3970 & 0.1348 \\
2 & 2 & no & 0.04444 & 0.03822 & 0.4153 & 0.1349 \\
2 & 3 & no & 0.04953 & 0.04264 & 0.4163 & 0.1345 \\
2 & 4 & no & 0.05214 & 0.04483 & 0.4168 & 0.1362 \\
1 & 3 & no & 0.04337 & 0.03732 & 0.4015 & 0.1326 \\
3 & 3 & no & 0.05186 & 0.04456 & 0.4178 & 0.1364 \\
2 & 1 & yes & 0.03140 & 0.02701 & 0.3970 & 0.1348 \\
2 & 2 & yes & 0.03298 & 0.02841 & 0.4052 & 0.1339 \\
2 & 3 & yes & 0.03368 & 0.02904 & 0.4085 & 0.1316 \\
2 & 4 & yes & 0.03395 & 0.02918 & 0.4105 & 0.1370 \\\bottomrule\end{tabular}\end{table}

\begin{figure}[H]\centering
\subfloat[]{\includegraphics[width=.32\textwidth]{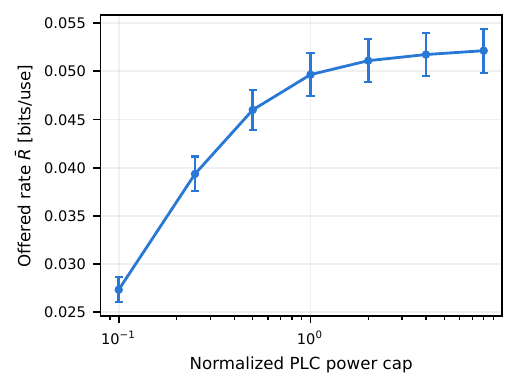}\label{fig:budget-plc}}\hfill
\subfloat[]{\includegraphics[width=.32\textwidth]{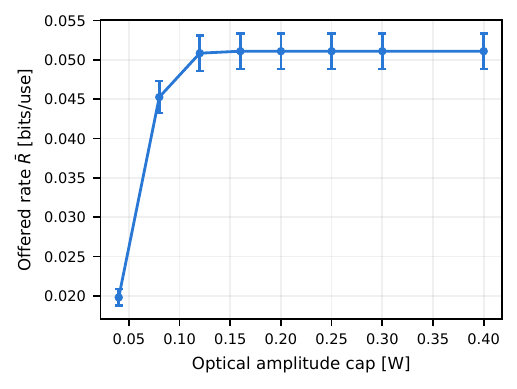}\label{fig:budget-opt}}\hfill
\subfloat[]{\includegraphics[width=.32\textwidth]{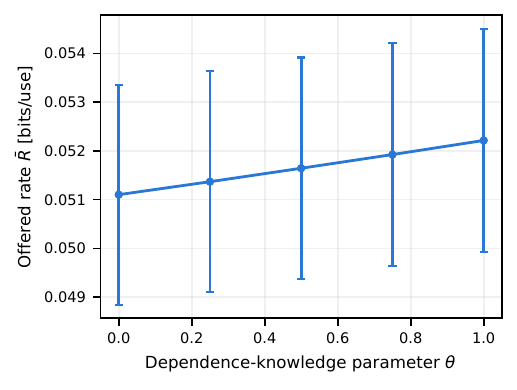}\label{fig:budget-theta}}
\caption{Offered rate on the sensitivity frames versus (a) the PLC power cap, (b) the optical amplitude cap and (c) the dependence-knowledge parameter $\theta$ ($\epsilon=0.20$, 95\% intervals).}
\end{figure}

\begin{figure}[H]\centering
\subfloat[PLC gain $\times0.2$]{\includegraphics[width=.45\textwidth]{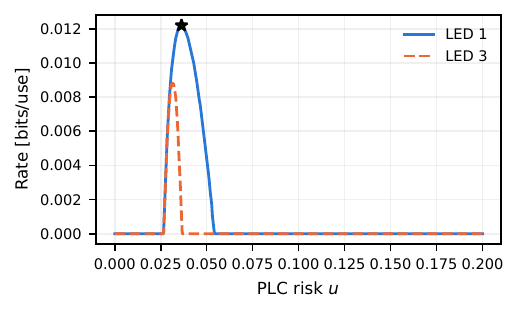}\label{fig:switch-a}}\hfill
\subfloat[PLC gain $\times1$]{\includegraphics[width=.45\textwidth]{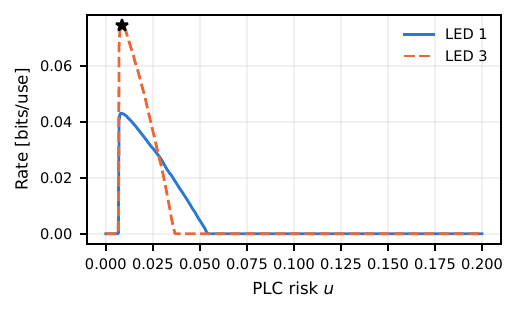}\label{fig:switch-b}}
\caption{End-to-end value versus PLC risk $u$ for each leading LED when only the PLC coefficient is scaled by (a) $0.2$ or (b) $1$; stars mark the optima.}\label{fig:switch}\end{figure}

\textbf{PLC-induced LED switching.} For a fixed split, the LED ranking does not depend on $g_\rP$, but the maximizing split does. Fig.~\ref{fig:switch} shows a generated state at $\epsilon=\WRisk$: with the PLC coefficient scaled by $0.2$ (Fig.~\ref{fig:switch-a}) the optimum is $u^\star=\WLowU$ with LED~\WLowLED{} ($\WLowRate$ bits per use); with the nominal coefficient (Fig.~\ref{fig:switch-b}) $u^\star=\WHighU$ with LED~\WHighLED{} ($\WHighRate$). Per-LED searches at tolerance $10^{-6}$ separate winner and runner-up by $\WLowSep$ and $\WHighSep$. Between the two multipliers the LED changes in \SwTwenty{} of \SwTwentyBase{} doubly admitted frames at $\epsilon=0.2$ and in \SwThirty{} of \SwThirtyBase{} at $\epsilon=0.3$, so the effect is a structural property rather than a practical gain in this geometry. Receive diversity: a known PLC receive-SNR multiplier raises the offered rate from \DivQuarter{} (0.25) to \DivOne{} (1) and \DivFour{} (4); $K=1\to4$ at $M=2$ gives \MWKone{}$\to$\MWKfour{}, but \MWKfourNorm{} with the total branch gain normalized.

\section*{S9\quad Numerical verification}
The suite of \NTests{} unit tests passes. The mutual-information table agrees with adaptive integration to \MIErr{} bits at \MIPoints{} SNR values. On \ScanFrames{} admitted sensitivity states an exhaustive scan of all \LatticePts{} lattice points lies inside every branch-and-bound bracket (mean \BBEvals{} evaluations; \BBms\,ms against \Scanms\,ms per state in single-core NumPy). A direct enumeration of \EnumCount{} combinations of power, amplitude, LED, risk split and a 1001-point time grid gives \EnumDirect{} against \EnumFrontier{} from the frontier, the difference being the time-grid rounding. An audit script recomputes every policy/law summary from the saved per-frame arrays.

\end{document}